\documentclass[prd,twocolumn,showpacs,preprintnumbers,superscriptaddress,floatfix,nofootinbib]{revtex4-2}
\usepackage{graphicx,booktabs}
\usepackage[caption=false]{subfig}
\usepackage{epstopdf}
\graphicspath{{figures/}}

\usepackage{amssymb}
\usepackage{amsmath,txfonts}
\usepackage{graphicx}
\usepackage{dcolumn}
\usepackage{color}
\usepackage{bm}
\usepackage[colorlinks,
citecolor=blue,
anchorcolor=green,
menucolor=orange,
linkcolor=red,
filecolor=red,
runcolor=pink,
urlcolor=blue,
frenchlinks=red]{hyperref}
\usepackage{multirow}
\usepackage{slashed}
\usepackage{ulem}
\usepackage[capitalize]{cleveref}

\makeatletter

\newcommand{\Rmnum}[1]{\expandafter\@slowromancap\romannumeral #1@}
\makeatother

\begin{document}
	
	\title{
		\boldmath  Probing high-mass hyperon resonances with the $K^{-}p \to \bar{K}_{2}^{*0}(1430)n$ reaction }

	\author{Xiao-Yun Wang}
	\email{xywang@lut.edu.cn}
	\affiliation{Department of physics, Lanzhou University of Technology, Lanzhou 730050, China}
	\affiliation{Lanzhou Center for Theoretical Physics, Key Laboratory of Theoretical Physics of Gansu Province, Lanzhou University, Lanzhou, Gansu 730000, China}
	
	\author{Jing Zhang}
	\affiliation{Department of physics, Lanzhou University of Technology, Lanzhou 730050, China}
	
	\begin{abstract}
		In this work, we employ an effective Lagrangian approach to examine the production mechanism of the reaction $K^{-}p \to \bar{K}_{2}^{*0}(1430)n$ and the role of intermediate high-mass hyperon resonances. Specifically, by performing a combined fit to the cross-section and polarization data for this reaction, we investigated two alternative scenarios with a common spin-parity assignment, $J^P=1/2^-$ or $J^P=3/2^+$, for all four candidate resonances, namely $\Sigma(3000)$, $\Sigma(2620)$, $\Sigma(2455)$, and $\Lambda(2585)$. We also calculate the spin-density matrix elements (SDMEs) of the final-state tensor meson. Finally, we extend the $2\to2$ scattering process to a $2\to3$ Dalitz analysis. Our results show that including the $s$-channel resonances improves the description of the measured total cross section, while the $t$-channel contribution dominates at forward angles. The two scenarios yield very similar cross sections, whereas several SDMEs show appreciable differences. This indicates that polarization observables are sensitive to the spin structure and can provide key information for distinguishing between the two spin-parity assignments and for further constraining the quantum numbers of the intermediate baryon resonances. However, the limited precision of the available data for $K^{-}p \to \bar{K}_{2}^{*0}(1430)n$ restricts our ability to determine the properties of the intermediate resonances and the associated physical quantities. Therefore, more precise measurements of this reaction would be highly desirable.
	\end{abstract}
	\maketitle
	
	\section{Introduction}
	
	Studies of strange-hadron production provide an important means of investigating hadron spectroscopy and strong-interaction dynamics in the nonperturbative regime of quantum chromodynamics (QCD)\cite{Hyodo2021,Klempt2010,Bulava2024,Ma:2026txa}. Considerable progress has been made in understanding strange-meson and hyperon spectra through experimental measurements and theoretical analyses. Analyzes of $K\pi$ scattering and coupled-channel fits to $K^-p$ reaction \cite{PDG2026,Pelaez2017,Kamano2014} data have advanced strange-meson and hyperon spectroscopy. Nevertheless, the resonance parameters, spin-parity assignments, and couplings to meson--baryon channels of a number of high-mass hyperon candidates remain poorly constrained, motivating further theoretical studies and more precise measurements\cite{Matveev2019,Kim2026PhiSigma}. Further investigations of strange-hadron production reactions are therefore essential for exploring the properties of these resonances and their underlying interaction mechanisms.
	
	The $K_2^*(1430)$ is a strange tensor meson with $J^P=2^+$ and is conventionally identified as the $1{}^3P_2$ strange meson in the quark model~\cite{Godfrey1985,Barnes2003,Pang2017}. Its resonance parameters have been studied in $K\pi$ scattering~\cite{Aston1988,Pelaez2017}, and its decay modes have been investigated through partial-wave analyses of $K\pi\pi$ final states produced in $K^-p$ reactions~\cite{Etkin1980,Baubillier1982,Aston1984,Aston1987}.An alternative interpretation treats the $K_2^*(1430)$ as a state dynamically generated by vector-meson interactions~\cite{GengOset2009}. This framework has also been applied to its radiative decays~\cite{Branz2010} and to its photoproduction in $\gamma p\to K_2^*(1430)\Lambda$ and $\gamma p\to K_2^*(1430)\Sigma$ ~\cite{Xie2016}. Hadronic production was measured in early $K^+p$ experiments~\cite{Bishop1969}. These measurements motivate a quantitative analysis of how the $K_2^*(1430)$ is produced in hadron-induced reactions.
	
	The reaction $K^-p\to\bar{K}_2^{*0}(1430)n$ offers a useful opportunity to investigate strange tensor-meson production mechanism and the possible contributions of intermediate hyperon resonances. Several early experiments measured the production cross sections of this reaction at different incident kaon momenta, with the tensor meson historically identified as $K^*(1400)$ or $K^*(1420)$~\cite{Ficenec1968,Focardi1965,Musgrave1967,McCubbin1975,AguilarBenitez1971,Schweingruber1968,Flaminio1979,Kang1968,Engelmann1972,Lauscher1975}. Partial-wave analyses of the $K^-\pi^+n$ final state provided further information on the spin-parity structure and spin-projection components of the tensor-meson signal~\cite{Deutschmann1972}. In particular, Estabrooks \textit{et al.} investigated the production amplitudes of $K^*(1420)$ using high-energy $K^-p$ scattering data and analyzed the corresponding exchange mechanisms within a Regge framework~\cite{Estabrooks1976}. These studies provide an experimental foundation for examining the nonresonant production mechanisms. Beyond unpolarized cross sections, the angular distributions of the $K\pi$ decay products offer additional information on the spin structure of the production amplitudes. In particular, the spin-density matrix elements (SDMEs) characterize the relative populations and interference of different spin-projection states, thereby providing complementary observables for investigating the spin-parity assignments of intermediate hyperon resonances~\cite{Chung1971}. Such polarization observables may therefore help distinguish between resonance scenarios that yield similar unpolarized cross sections. Although coupled-channel analyses of $K^-p$ reactions have provided important information on $\Lambda^*$ and $\Sigma^*$ resonances~\cite{Kamano2014,Kamano2015}, the $\bar{K}_2^*(1430)N$ channel was not included in those studies. Consequently, the couplings of high-mass hyperon candidates to this final state remain largely unexplored. A quantitative investigation of this reaction may therefore provide additional constraints on their contributions and properties.
	
	In this work, we employ an effective Lagrangian approach to calculate and analyze the production mechanism of excited hyperon states in the $K^-p \to \bar{K}_2^{\ast 0}(1430)n$ reaction. Within this framework, we describe the $t$-channel contributions using Reggeized $\pi$ and $\rho$ exchanges and introduce high-mass excited hyperon states to account for the $s$-channel contributions, considering two spin-parity assignments, $J^P=1/2^-$ and $3/2^+$. Through this analysis, we use polarization observables to obtain key information for further constraining the $J^P$ quantum numbers of the intermediate resonances. In addition, we analyze the $K^-p \to \bar{K}_2^{\ast 0}(1430)n \to K^-\pi^+n$ Dalitz process and assess the feasibility of measuring it experimentally, with the aim of providing a theoretical basis for future experiments.
	
	This paper is organized as follows. Section~\ref{zhangjie2} presents the effective Lagrangians and production amplitudes. Section~\ref{zhangjie3} defines the observables and presents the numerical results. Section~\ref{zhangjie4} discusses the three-body final state, the Dalitz distributions, and their experimental implications. Section~\ref{zhangjie5} summarizes the results.
	
	\section{THEORETICAL FRAMEWORK} \label{zhangjie2}  
	
\begin{figure}[htbp]
		\centering
		\includegraphics[width=1\linewidth]{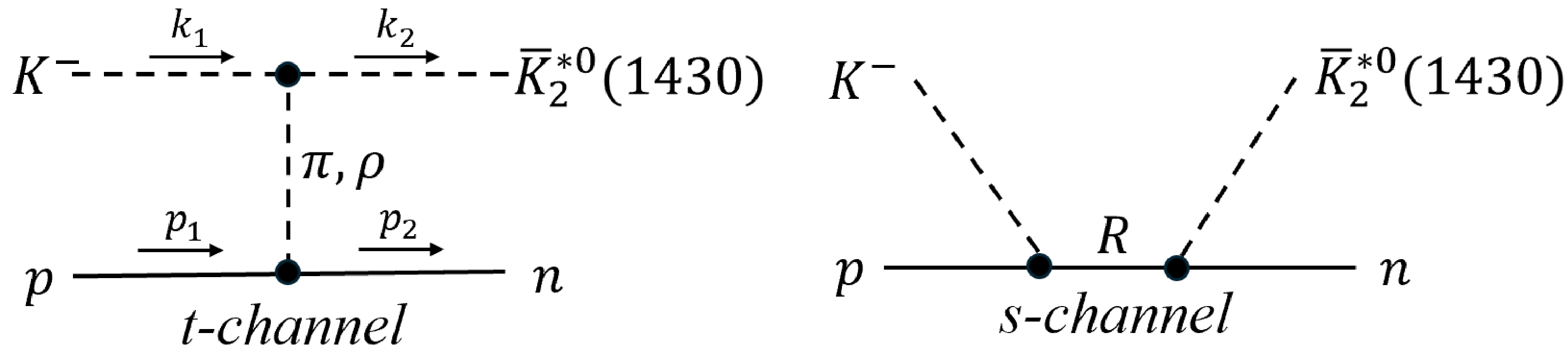}
		\caption{Feynman diagrams for the $K^- p \rightarrow \bar{K}_2^{*0}(1430)n$ reaction.}
		\label{fig1}
	\end{figure}

	In this section, We employ a Regge model that combines the effective Lagrangian approach with Regge phenomenology. The tree-level Feynman diagrams for the reaction $K^- p \to \bar{K}_2^{*0}(1430) n$ are shown in \cref{fig1}, including the $t$-channel meson exchange and the $s$-channel excited hyperons ($ \equiv R$) exchange. The four-momenta of the initial $K^-$ and proton are denoted by $k_1$ and $p_1$, while $k_2$ and $p_2$ correspond to those of the final-state $\bar{K}_2^{*0}(1430)$ ($\equiv \bar{K}_2^{*}$) and neutron, respectively.
	
	We consider four excited hyperon resonances, namely $\Sigma(3000)$, $\Sigma(2620)$, $\Sigma(2455)$, and $\Lambda(2585)$ in the $s$ channel. The masses of these resonances lie within the center-of-mass energy region investigated in this work. In particular, $\Sigma(2455)$, $\Lambda(2585)$, and $\Sigma(2620)$ are located in the relatively low-energy region above the production threshold, while the mass of $\Sigma(3000)$ is close to the energy region where a pronounced structure is observed in the total experimental cross section around $W\simeq 3.0\,\mathrm{GeV}$. Furthermore, $\Lambda$ and $\Sigma$ hyperons carry isospins $I=0$ and $I=1$, respectively, and both can contribute to the $s$-channel reaction mechanism. We therefore select these four excited hyperons as representative candidates for investigating the $s$ channel resonance contributions. Since their spin-parity quantum numbers have not yet been firmly established experimentally, we consider two alternative models to avoid introducing additional free parameters, assigning the same $J^P$ to all four candidate resonances within each model, the $J^P=1/2^-$ assignment allows an $S$-wave coupling to the initial $K^-p$ state, and the $J^P=3/2^+$ assignment allows for an $S$-wave coupling to the final $\bar K_2^{*0}(1430)n$ state. Given the limited experimental information, additional excited hyperons are not included in the present analysis to keep the number of free parameters manageable. This unified treatment is a simplified assumption motivated by the current data precision, aimed at identifying systematic differences between the two spin-parity assignments in the polarization observables.
	
	To investigate kaon-induced production of $K_{2}^{\ast }(1430)\mathrm{n}$, we employ relevant interaction Lagrangians, which have been used in previous studies\cite{Wang:2015kia,Wang:2024qnk,Liu:2006tf,Gao:2026hjv,Wang:2023lia,Wu:2023ywu,Yu:2011fv,Nys2018}.The effective Lagrangians for the $t$-channel involving $\pi$ and $\rho$ exchanges are given as follows:
	\begin{align}
		\mathcal{L}_{\pi NN}&= -i g_{\pi NN}\bar{N}\gamma_{5}\bm{\tau}\cdot\bm{\pi}N ,
		\label{eq:L_piNN}\\[0pt]
		\mathcal L_{\rho NN}&=-g_{\rho NN}\bar N \left[ \gamma^\mu\boldsymbol{\tau}\cdot\boldsymbol{\rho}_\mu-\frac{\kappa_{\rho NN}}{2m_N}\sigma^{\mu\nu}\boldsymbol{\tau}\cdot\bigl(\partial_\nu\boldsymbol{\rho}_\mu\bigr)\right]N,\label{eq:L_rhoNN}\\[0pt]%
		\mathcal{L}_{K_{2}^{*}K\pi}&= \frac{g_{K_{2}^{*}K\pi}}{2m_{K_{2}^{*}}}K_{2}^{*\mu\nu}\Big[K\partial_{\mu}\partial_{\nu}\pi+\partial_{\mu}\partial_{\nu}K\,\pi\nonumber\\&\qquad-2\partial_{\mu}\pi\partial_{\nu}K\Big]+\mathrm{H.c.}, \label{eq:L_K2Kpi}\\[0pt]%
		\mathcal L_{K_2^*K\rho}&=\frac{g_{K_2^*K\rho}}{m_K^2}\,\varepsilon^{\alpha\beta\mu\nu}(\partial_\alpha K_{2\,\beta}^{*\,\sigma})(\partial_\mu \rho_\nu)(\partial_\sigma K).\label{eq:L_K2Krho}
	\end{align}
	For the $s$-channel, the effective Lagrangians read
	\begin{align}
		\mathcal{L}_{KNR}^{1/2^-} &= g_{KNR}^{1/2^-} \bar{R} K N + \text{H.c.},\label{eq:knr1} \\
		\mathcal{L}_{K_2^*NR}^{1/2^-} &= -i \frac{g_{K_2^*NR}^{1/2^-}}{2m_N} \bar{N} \gamma_5 \big(\gamma_\mu \overleftrightarrow{{\partial}_\nu} + \gamma_\nu \overleftrightarrow{{\partial}_\mu}\big) R K_2^{* \mu\nu} + \text{H.c.}, \label{eq:k2star1} \\
		\mathcal{L}_{KNR}^{3/2^+} &= \frac{g_{KNR}^{3/2^+}}{m_K} \bar{R}_\mu \big(\partial^\mu K\big) N + \text{H.c.}, \label{eq:knr32} \\
		\mathcal{L}_{K_2^*NR}^{3/2^+} &= g_{K_2^*NR}^{3/2^+} \bar{N} \gamma_5 \gamma^\nu R^\mu K_{2\mu\nu}^{*} + \text{H.c.}, \label{eq:k2star32}
	\end{align}
	the two-sided derivative is defined as
	\begin{align}
		\bar{N} \overleftrightarrow{\partial}_\mu R &= \bar{N}\,(\partial_\mu R) - (\partial_\mu \bar{N})\, R, 
	\end{align}
	where $\bm{\tau}$ represents the Pauli matrices. The symbols $\pi$, $\rho$, $K$ and $K_{2}^{*\mu\nu}$ denote the fields of the $\pi$, $\rho$, $K$ and $K_{2}^{*}$ kaon mesons, respectively. Similarly, $N$ and $R$ correspond to the nucleon and relevant baryon fields, respectively. The parameters $m_{K}$ and $m_{K_{2}^{*}}$ denote the masses of the kaon and $K_{2}^{*}$ meson, respectively.
	
	Numerous theoretical studies \cite{Machleidt:1987hj,Baru:2011bw,Gao:2026hjv,Wang:2023lia,Chen:2020zzz} have reported the coupling constants for the $\pi NN$ and $\rho NN$ interactions. In this work, we adopt the following values:$g_{\pi NN}^{2}/4\pi=14.4$, $g_{\rho NN}^{2}/4\pi=0.84$, and take $\kappa_{\rho NN}=6.1$. The coupling constants $g_{K_{2}^{*}K\pi}$ and $g_{K_{2}^{*}K\rho}$ can be determined from the corresponding decay widths $\Gamma_{K_{2}^{*}\rightarrow K\pi}$ and $\Gamma_{K_{2}^{*}\rightarrow K\rho}$. Following the treatments of strong tensor-meson decays and effective interactions in Refs\cite{Qiao2024,Nys2018}, we construct the decay amplitudes from the above Lagrangians. Averaging over the initial spin states, summing over the final-state polarizations where applicable, and integrating over the two-body phase space, we obtain the following expressions for the partial decay widths
	\begin{align}
		\Gamma_{K_{2}^{*}\rightarrow K\pi}=&\frac{M_{K_{2}^{*}}}{480\pi}g_{K_{2}^{*}K\pi}^{2}\left(1-\frac{4m_{K}m_{\pi}}{M_{K_{2}^{*}}^{2}}\right)^{\frac{5}{2}},\label{eq:Gamma_K2Kpi}\\[-6pt] 
		\Gamma_{K_{2}^{*}\rightarrow K\rho}=&\frac{g_{K_{2}^{*}K\rho}^{2}}{100\pi m_{K}^{4}}\left|\bm{p}_{\rho}^{\,c.m.}\right|^{5},\label{eq:Gamma_K2Krho}
	\end{align}
	with
	\begin{align}
		\left|\bm{p}_{\rho}^{\,c.m.}\right|=\frac{\lambda^{\frac{1}{2}}\left(M_{K_{2}^{*}}^{2},m_{K}^{2},m_{\rho}^{2}\right)}{2M_{K_{2}^{*}}},\label{eq:p_rho} 
	\end{align}
	here, the Källén function is defined as $\lambda(x,y,z)=(x-y-z)^2-4yz$, $m_{\rho}$, $m_{K}$, and $M_{K_{2}^{\ast}}$ represent the masses of the $\rho$, $K$, and $K_{2}^{\ast}$ mesons, respectively. Using the experimental data of the $K_{2}^{\ast }$ meson from PDG\cite{PDG2026}, the coupling constant $g_{K_{2}^{\ast}K\pi}$ and $g_{K_{2}^{\ast}K\rho}$  can be calculated. For the neutral $K_{2}^{\ast}$ meson with mass $M_{K_{2}^{\ast}}=1432\,\mathrm{MeV}$ and total decay width taken as $\Gamma_{K_{2}^{\ast}}=109\,\mathrm{MeV}$ with branching ratio $\mathrm{BR}({K_{2}^{\ast}\rightarrow K\pi})=0.49$, $\mathrm{BR}({K_{2}^{\ast}\rightarrow K\rho})=0.08$, we obtain $g_{K_{2}^{\ast}K\pi}=9.02$, $g_{K_{2}^{\ast}K\rho}=2.14$, respectively.
	
	Since no experimental measurements of the branching fractions are currently available for the candidate intermediate resonances, We treat the corresponding products of coupling constants as free phenomenological parameters and fit them to the available data to capture the overall trends. The masses and other properties of the resonances used in the calculation are summarized in \cref{tab:four}.
	\begin{table}
		\renewcommand\arraystretch{1.5}
		\centering
		\footnotesize
		\caption{Candidate hyperon states included in the present calculation. The listed properties are taken from the PDG\cite{PDG2026},The width of  $\Sigma(3000) $ is treated as a free parameter in the calculation.}
		\label{tab:four}
		\setlength{\tabcolsep}{5mm}
		\begin{tabular}{cccc}
			\hline\hline
			State & $J^P$ & $M(\mathrm{MeV})$ & $\Gamma(\mathrm{MeV})$ \\
			\hline
			$\Sigma(3000)$  & $-$ & $3000$ & $-$ \\
			\hline
			$\Sigma(2620)$  & $-$ & $2620$ & $175$ \\
			\hline
			$\Sigma(2455)$  & $-$ & $2455$ & $140$ \\
			\hline
			$\Lambda(2585)$ & $-$ & $2585$ & $300$ \\
			\hline\hline
		\end{tabular}
	\end{table}
	
	In our calculation, the phenomenological form factors are introduced to account for the internal structure of the hadrons\cite{Gao:2026hjv,Wang:2024whi}.For the $t$-channel, the form factors are as follows,
	\begin{equation}
		F_{t}(q^{2})=\exp(-({m_{\mathrm{}}^{2}-q^{2}})/{\Lambda_{t}^{2}}), 
	\end{equation}
	for the $s$-channel as follows,
	\begin{align}
		F_{s}(q^{2})=\frac{\Lambda_{s}^{4}}{\Lambda_{s}^{4}+(q^{2}-m^{2})^2},  
	\end{align}  
	where $q$ and $m$ are the four-momentum and mass of the exchanged particles, respectively. The corresponding cutoff parameters and ${\varLambda }_{\pi }$, ${\varLambda }_{\rho}$ and ${\varLambda }_{s}$ are determined by fitting the theoretical predictions to the available experimental data.
	
	With the above Lagrangians, the scattering amplitude of the reaction $K^- p \to \bar{K}_2^{*0}(1430) n$ is given by:    
	\begin{align}
		\mathcal M_{\lambda,s_n,s_p}=&\epsilon_{\mu\nu}^{*}(k_2,\lambda)\,\bar u_n(p_2,s_n)
		\\\nonumber &(\mathcal A_{t,\pi}^{\mu\nu}+\mathcal A_{t,\rho}^{\mu\nu}+\sum_R\mathcal A_{s,R^{(J^P)}}^{\mu\nu})u_p(p_1,s_p).
	\end{align}
	where $\epsilon_{\mu\nu}^{*}(k_2,\lambda)$ is the polarization tensor of the outgoing tensor meson $\bar K_2^{*0}(1430)$ with helicity $\lambda=\pm2,\pm1,0$, while $s_n$ and $s_p$ denote the spinor projections of the final neutron the initial proton. The two $J^P$ assignments are evaluated separately. The spin-2 polarization sum is
	\begin{align}
		\Pi^{(2)}_{\mu\nu,\alpha\beta}
		&\equiv\sum_{\lambda=-2}^{2}\epsilon_{\mu\nu}(k_2,\lambda)\,\epsilon_{\alpha\beta}^{*}(k_2,\lambda)\nonumber\\&=\frac{1}{2}\left(\tilde g_{\mu\alpha}\tilde g_{\nu\beta}+\tilde g_{\mu\beta}\tilde g_{\nu\alpha}\right)-\frac{1}{3}\tilde g_{\mu\nu}\tilde g_{\alpha\beta},\label{eq:spin2-polarization-sum}
	\end{align}
	in which
	\begin{align}
		\tilde g_{\mu\nu}&=-g_{\mu\nu}+\frac{k_{2\mu}k_{2\nu}}{m_{K_2^*}^2},\label{eq:spin2}
	\end{align}
	The reduce amplitudes for the $t$- and $s$-channel contributions read as:
	\begin{align}
		\mathcal A_{t,\pi}^{\mu\nu}&=\sqrt{2}\,
		\frac{g_{K_2^*K\pi}g_{\pi NN}}{2m_{K_2^*}}\,F_t(q^2)\frac{1}{t-m_\pi^2}
		\nonumber\\[-2pt]&\quad\times
		\left[-q_t^\mu q_t^\nu-k_1^\mu k_1^\nu+2q_t^\mu k_1^\nu\right]\gamma_5,\label{eq:amp-pion}\\
		\mathcal A_{t,\rho}^{\mu\nu}&=-\sqrt{2}\,\frac{g_{K_2^*K\rho}g_{\rho NN}}{m_K^2}\,F_{t}(q^2)\frac{1}{t-m_\rho^2}\nonumber\\[-2pt]&\quad\times\varepsilon^{\alpha\mu\beta\delta}k_{2\alpha}q_{t\beta}k_1^\nu\mathcal P_\delta{}^\xi(q_t)\nonumber\\[-2pt]&\quad\times\left[\gamma_\xi-\frac{\kappa_{\rho NN}}{4m_N}\left(\gamma_\xi\slashed q_t-\slashed q_t\gamma_\xi\right)\right],\label{eq:amp-rho}\\
		\mathcal A_{s,R^{(1/2^-)}}^{\mu\nu}&=i\,\frac{g_{KNR}^{1/2^-}g_{K_2^*NR}^{1/2^-}}{2m_N}\,F_s(q^2)\gamma_5\left(\gamma^\mu P^\nu+\gamma^\nu P^\mu\right)\nonumber\\[-2pt]&\quad\times
		\frac{\left(\slashed q_s+M_R\right)}{s-M_R^2+iM_R\Gamma_R},\label{eq:amp-half-minus}\\
		\mathcal A_{s,R^{(3/2^+)}}^{\mu\nu}&=\frac{g_{KNR}^{3/2^+}g_{K_2^*NR}^{3/2^+}}{m_K}\,F_s(q^2)\gamma_5\gamma^\nu\nonumber\\[-2pt]&\quad\times\frac{\left(\slashed q_s+M_R\right)}{s-M_R^2+iM_R\Gamma_R}\Delta^{\mu\alpha}(q_s)\,k_{1\alpha}\label{eq:amp-three-half-plus}
	\end{align}
	with
	\begin{align}
		\mathcal P_\delta{}^\xi(q_t)&=-\delta_\delta{}^\xi+\frac{q_{t\delta}q_t^\xi}{m_\rho^2},\label{eq:rho-propagator-numerator}\\
		\Delta^{\mu\alpha}(q_s)&= -g^{\mu\alpha} + \frac{1}{3}\gamma^\mu\gamma^\alpha\nonumber\\&\quad + \frac{1}{3M_R}\left(\gamma^\mu q_s^\alpha-\gamma^\alpha q_s^\mu\right)+ \frac{2q_s^\mu q_s^\alpha}{3M_R^2},\label{eq:Delta}
	\end{align}   
	where $q_t=k_1-k_2$, $q_s=k_1+p_1=k_2+p_2$, $s=q_s^2$, $t=q_t^2$ are Mandelstam variables, $P=q_s+p_2$ is the momentum combination generated by the two-sided derivative at the decay vertex, respectively.
	
	The Regge trajectory model has proven to be successful in analyzing hadron production at high energies \cite{PhysRevC.81.035206,Wang:2015xwa,Haberzettl:2015exa,Wang:2017plf}. It provides a framework for study the spectral behavior of traditional light mesons \cite{Anisovich:2000kxa}. In this model, the Reggeization procedure is performed by replacing the $t$- channel propagator in the Feynman amplitudes (Eqs. (\ref{eq:amp-pion}) and (\ref{eq:amp-rho})) with the Regge propagator, which can be expressed as follows:
	\begin{eqnarray}
		\frac{1}{t-m_{\pi}^{2}}\rightarrow\left(\frac{s}{s_{\mathrm{scale}}}\right)^{\alpha_{\pi}(t)}\frac{\pi\alpha_{\pi}^{\prime}}{\Gamma[1+\alpha_{\pi}(t)]\sin[\pi\alpha_{\pi}(t)]},\\
		\frac{1}{t-m_{\rho}^{2}}\rightarrow\left(\frac{s}{s_{\mathrm{scale}}}\right)^{\alpha_{\rho}(t)}\frac{\pi\alpha_{\rho}^{\prime}}{\Gamma[1+\alpha_{\rho}(t)]\sin[\pi\alpha_{\rho}(t)]},
	\end{eqnarray}%
	The scale factor $s_{\mathrm{scale}}$ is fixed at $1\,\mathrm{GeV}$. The Regge trajectories for $\alpha_{\pi}(t)$ and $\alpha_{\rho}(t)$ are taken as\cite{Yu:2011zu}: 
	\begin{align}
		\alpha_{\pi}(t)=0.70(t-m_{\pi}^{2}),  
		\alpha_{\rho}(t)=0.8t+0.55.
	\end{align}
	As can be seen, the introduction of the Regge model does not introduce any additional free parameters.
	
	\section{NUMERICAL  RESULTS}\label{zhangjie3}
	
	After completion of the preparation, the reduced four-momentum transfer distribution $t'$($t' =t- t_{\text{min}}$) for reaction $K^-p\to\bar{K}_2^{*0}(1430)n$ can be calculated and used for the correlation analysis with experimental data. In the center of mass(c.m.)frame, the reduced four-momentum transfer $t'$-distribution is given by:
	\begin{equation}
		\label{Aamp}
		\frac{d\sigma}{d|t'|}=\frac{1}{64\pi s}\frac{1}{|\vec{k}_1^{\,\mathrm{c.m.}}|^2}\left(\frac{1}{2}\sum_{{\lambda},{s_n,s_p}}\left|\mathcal{M}_{\lambda,s_n,s_p}\right|^2\right).
	\end{equation}
	where $t'$ denotes the reduced four-moment transfer, $t_{\min}$ is the value of $t$ at the forward scattering cos$\theta=1$ and $\vec{k}_1^{\,\mathrm{c.m.}}$ is the center of mass three-moment of the initial $K$ meson, respectively.
	
	In addition to the momentum transfer distribution, we investigate the polarization observables of the tensor meson produced $\bar{K}_2^{*0}(1430)$ in the reaction $K^-p\to\bar{K}_2^{*0}(1430)n$. Since the tensor meson has spin $J=2$, its spin states in the Gottfried–Jackson(GJ) frame are characterized by five spin projections, $\lambda=0,\pm1,\pm2$, along the GJ quantization axis. Spin-density matrix elements (SDMEs) are defined in terms of the helicity amplitudes as\cite{Chen:2020zzz,WangWeiHuang2026,Schilling1970}
	\begin{equation}
		\rho_{\lambda\lambda'}=\frac{\displaystyle\sum_{s_p,s_n}\mathcal{M}_{\lambda,s_n,s_p}\mathcal{M}^{*}_{\lambda',s_n,s_p}}{\displaystyle\sum_{\lambda'',s_p,s_n}\left|\mathcal{M}_{\lambda'',s_n,s_p}\right|^2},\qquad\mathrm{Tr}\rho=1.\label{eq:sdme_definition}
	\end{equation}
	
	We calculate SDMEs $\rho_{00}$, $\rho_{11}$, $\rho_{22}$, $\rho_{1,-1}$, $\rho_{2,-2}$, and $\mathrm{Re}\rho_{20}$. The diagonal elements describe the populations of the corresponding tensor-meson helicity states, whereas the off-diagonal elements characterize coherence between different helicity states. These observables provide complementary information on the helicity structure of the production amplitudes and help constrain the underlying reaction mechanisms.
	
	\subsection{Production of the R with $J^P=1/2^-$}
	
	Using the theoretical model described above, we determine the free parameters for the reaction $K^-p \to \bar{K}_2^{\ast 0}(1430)n$ by performing a simultaneous fit to the available data on the total cross section, the distributions $t'$ and the elements of the spin-density matrix. We minimize the $\chi^2$ function using the Minuit2 package. The best-fit parameter values are listed in \cref{tab:12-}, where $g_R^{1/2^-} \equiv g_{KNR}^{1/2^-}g_{K_2^*NR}^{1/2^-}$ denotes the product of the two coupling constants associated with resonance $R$ under the $J^P=1/2^-$ assignment. The fit without the contribution of the $R{[1/2^-]}$ yields $\chi^2/\mathrm{d.o.f.}=11.35$, Including the $R[1/2^-]$ contribution in the full model improves the fit, reducing $\chi^2/\mathrm{d.o.f.}$ to $4.22$. This improvement in the description of the data indicates that the $s$-channel resonances make non-negligible contribution to the reaction.
	\begin{table}[h]
		\renewcommand\arraystretch{1.35}
		\caption{Fitted values of the free parameters with all experimental data in Ref.\cite{Ficenec1968,Focardi1965,Musgrave1967,McCubbin1975,AguilarBenitez1971,Schweingruber1968,Flaminio1979,Kang1968,Engelmann1972,Lauscher1975}}
		\label{fit}{\footnotesize\centering}
		\setlength{\tabcolsep}{2mm}
		\begin{tabular}{ccccccc}
			\hline\hline
			Parameter & Full model(with $R{[J^{p}=1/2^-]})$& without $R$\\
			\hline
			$\Lambda_\pi$ &  $0.54\pm0.02$ &  $0.55\pm0.02$\\
			
			$\Lambda_\rho$ & $1.39\pm0.09$ & $1.06\pm0.07$ \\
			
			$\Lambda_s$ & $1.99\pm0.57$ & $-$\\ 
			
			$g_{\Sigma(3000)}^{1/2^-}$ & $-0.11\pm0.02$ & $-$ \\ 
			
			$g_{\Sigma(2620)}^{1/2^-}$ & $0.61\pm0.44$ & $-$ \\
			
			$g_{\Sigma(2455)}^{1/2^-}$ & $0.57\pm0.18$ & $-$ \\
			
			$g_{\Lambda(2585)}^{1/2^-}$ & $-1.21\pm0.68$ & $-$ \\
			
			$\Gamma_{\Sigma(3000)}$ & $150\pm20$ (MeV)& $-$ \\
			\hline
			$\chi^2/{\rm d.o.f.}$ & $4.22$ & $11.35$ \\
			\hline\hline
		\end{tabular}
		\label{tab:12-}
	\end{table}
	\begin{figure}[htbp]
		\centering
		\includegraphics[width=1\linewidth]{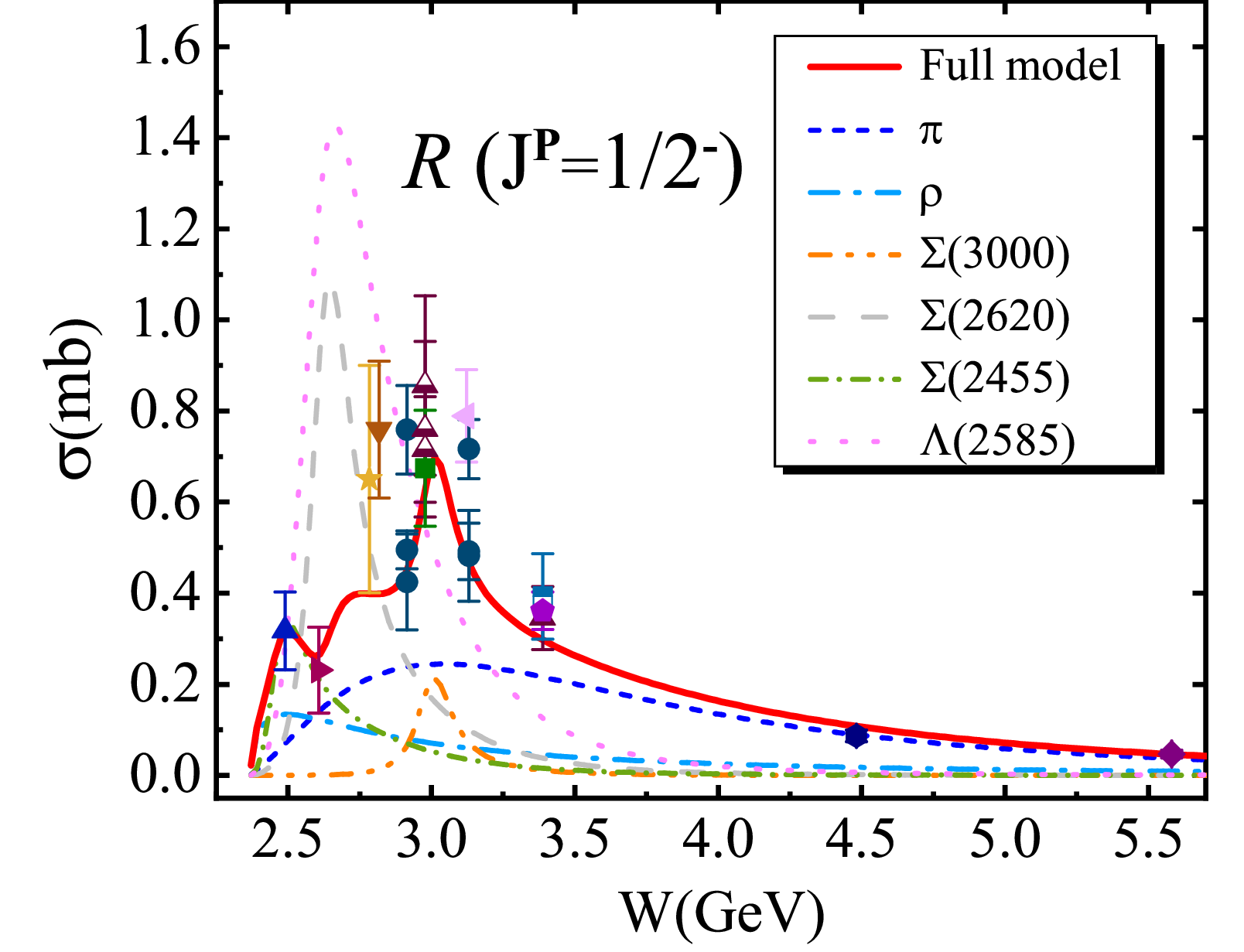}
		\caption{Total cross section for the $K^-p\to\bar{K}_2^{*0}(1430)n$ reaction as a function of the center-of-mass energy $W$. The experimental data are taken from Refs.~\cite{Ficenec1968,Focardi1965,Musgrave1967,McCubbin1975,AguilarBenitez1971,Schweingruber1968,Flaminio1979,Kang1968,Engelmann1972,Lauscher1975}, with different symbols representing data from different references. The calculations are performed using the fitted parameters listed in \cref{tab:12-}. The red solid line represents the full model calculation, including interference effects among different reaction mechanisms. The dashed lines in different colors represent the individual contributions from the $\pi$ and $\rho$ meson exchanges and the $\Sigma(3000)$, $\Sigma(2620)$, $\Sigma(2455)$, and $\Lambda(2585)$ resonances, respectively. Here, the spin-parity quantum number of the $R$ is $J^P=1/2^-$. }
		\label{fig 2}
	\end{figure}
	\begin{figure*}[t]
		\centering
		\subfloat{
			\includegraphics[width=0.49\textwidth]{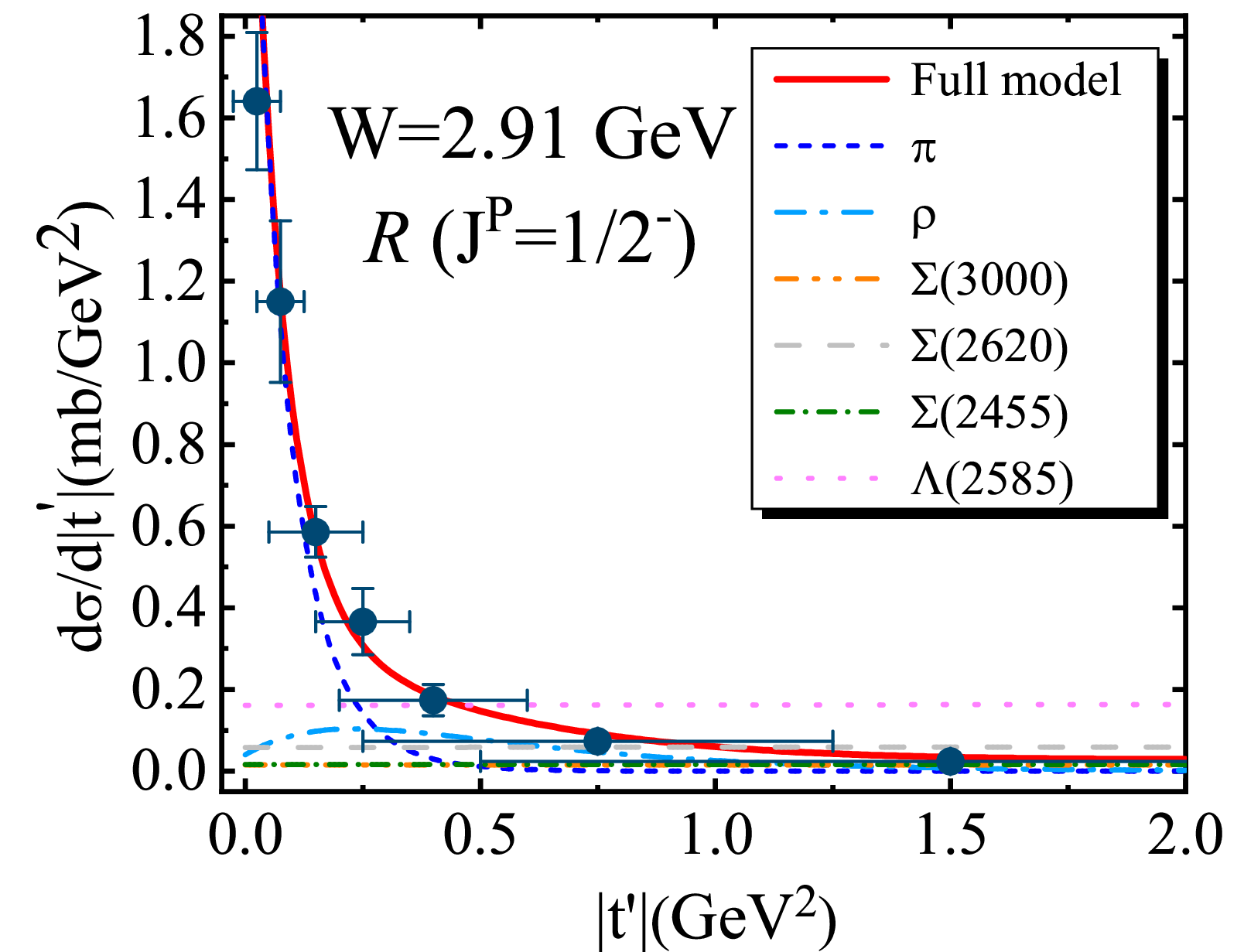}}
		\hfill
		\subfloat{
			\includegraphics[width=0.49\textwidth]{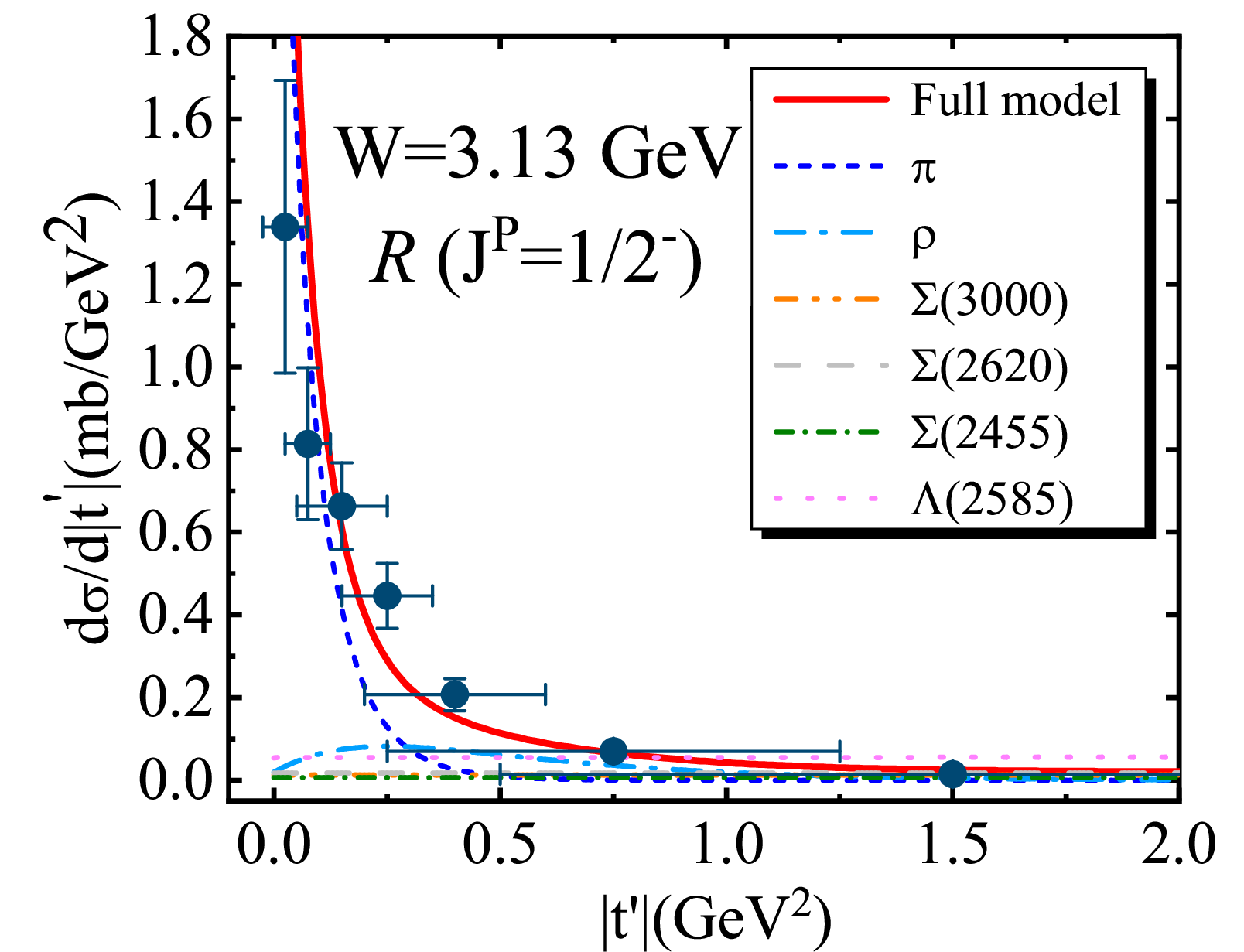}}
		\caption{ Differential cross section as a function of the momentum transfer variable $|t'|$ distribution for the $K^{-}p\rightarrow \bar{K}_{2}^{\ast 0}\left(1430\right)n$ reaction at W=2.91 GeV and W=3.13 GeV. The experimental data are taken from Ref.\cite{AguilarBenitez1971}. Here, the notation is the same as that in \cref{fig 2}.}
		\label{fig 3}
	\end{figure*}
	\begin{figure*}[htbp]
		\centering
		\includegraphics[width=1\linewidth]{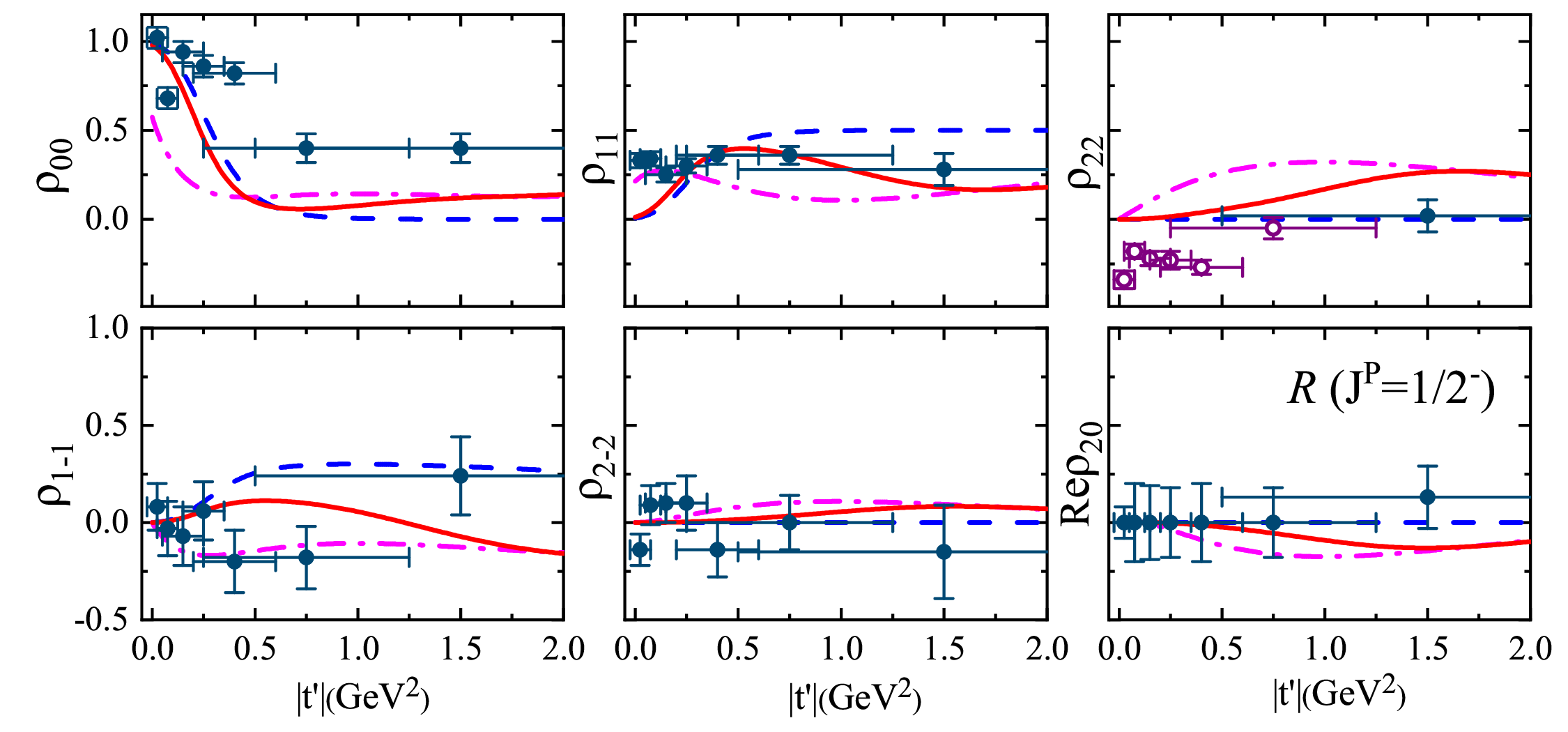}
		\caption{Spin-density matrix elements $\rho_{00}$, $\rho_{11}$, $\rho_{22}$, $\rho_{1-1}$, $\rho_{2-2}$, and $\mathrm{Re}\,\rho_{20}$ of the $\bar{K}_{2}^{*0}(1430)$ in the Gottfried--Jackson frame as functions of the reduced momentum transfer $|t'|$ distribution. The experimental data are taken from Ref.~\cite{AguilarBenitez1971} and were extracted from the combined samples at laboratory beam momenta $p_{\mathrm{lab}}=3.9$ and $4.6\,\mathrm{GeV}/c$, corresponding to center-of-mass energies $W=2.91$ and $3.13\,\mathrm{GeV}$, respectively. The red solid, blue dashed, and pink dash-dotted lines represent the full model, the nonresonant background, and the resonance contributions, respectively. The purple open circles mark unphysical negative values extracted from the experimental data. The analysis in Ref.~\cite{AguilarBenitez1971} suggested that these values may arise from interference between the resonant signal and other $K\pi$ partial waves.Here, the spin-parity quantum number of the $R$ is $J^P=1/2^-$.}
		\label{fig 4}
	\end{figure*} 
	\begin{figure*}[htbp]
		\centering
		\includegraphics[width=1\linewidth]{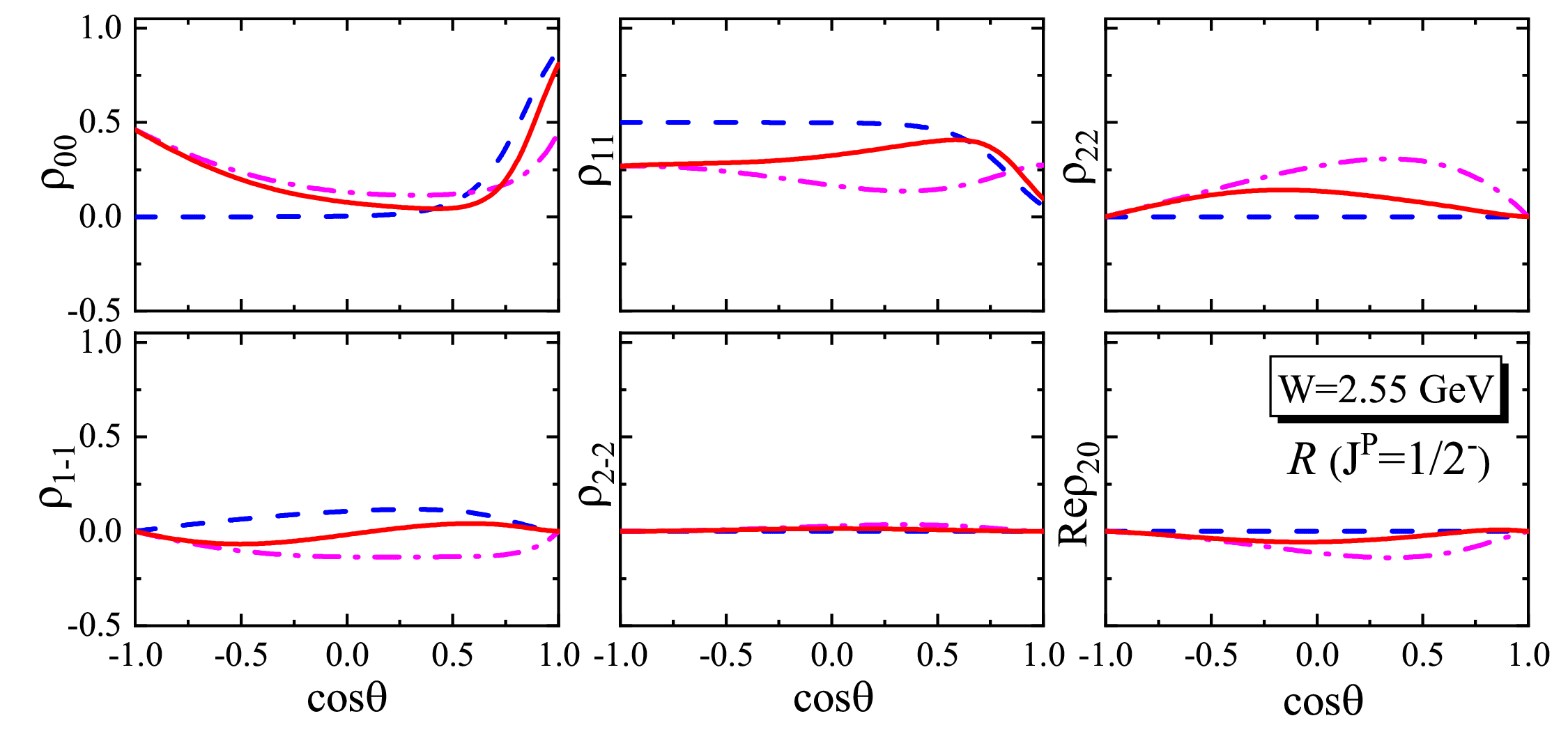}
		\caption{ Predicted angular distributions of $\rho_{00}$, $\rho_{11}$, $\rho_{22}$, $\rho_{1,-1}$, $\rho_{2,-2}$ and $Re\rho_{20}$ as functions of $\cos\theta$ for the reaction $K^-p\to\bar{K}_2^{*0}(1430)n$  at the center-of-mass energy $W=2.55~\mathrm{GeV}$. Here, the notation is the same as that in \cref{fig 4}.}
		\label{fig 5}
	\end{figure*}
	\begin{figure*}[htbp]
		\centering
		\includegraphics[width=1\linewidth]{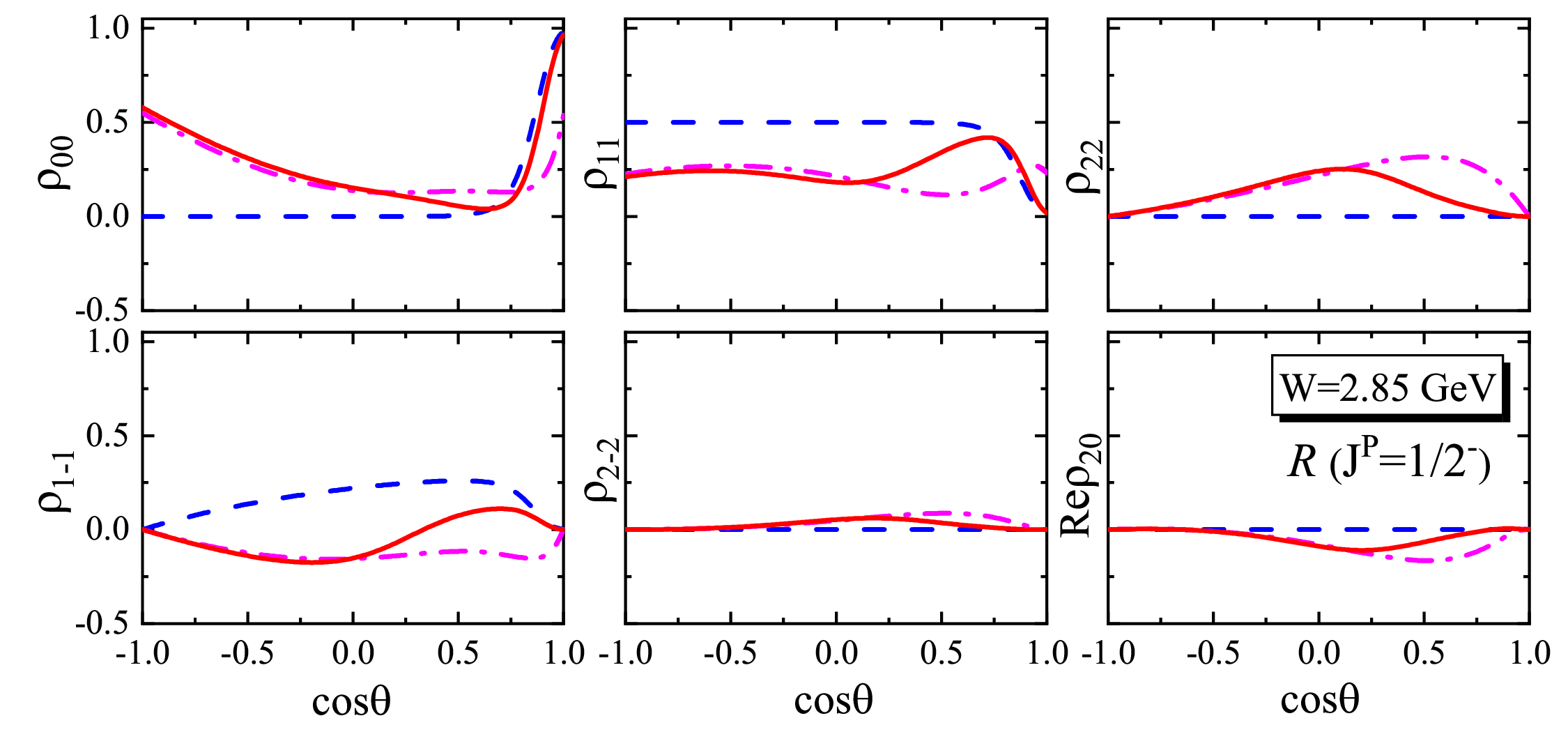}
		\caption{Predicted angular distributions of $\rho_{00}$, $\rho_{11}$, $\rho_{22}$, $\rho_{1,-1}$, $\rho_{2,-2}$ and $Re\rho_{20}$ as functions of $\cos\theta$ for the reaction $K^-p\to\bar{K}_2^{*0}(1430)n$  at the center-of-mass energy $W=2.85~\mathrm{GeV}$. Here, the notation is the same as that in \cref{fig 4}}
		\label{fig 6}
	\end{figure*} 
	
	The total cross section for the reaction ${{K}}^{-}{p}\rightarrow {{\bar{K}}}_{2}^{\ast0}\left(1430\right){n}$ with $R$ having $J^P=1/2^-$ is illustrated in \cref{fig 2}. The full model captures a good description of the overall energy dependence of the measured total cross section data. The shape of the full-model curve reflects the coherent superposition of the amplitudes, and the individual curves exhibit different energy dependences in the low- and intermediate-energy regions. Comparing the full model with the contributions from the $t$-channel $\pi$ and $\rho$ exchanges, we find that these exchanges alone have difficulty reproducing the structure near $W \simeq 3\,\mathrm{GeV}$, while including the resonances improves the full model's description of the overall energy dependence. This indicates that the resonance contributions play a key role in this reaction.
	
	The distribution $t'$ for the reaction ${{K}}^{-}{p}\rightarrow {{\bar{K}}}_{2}^{\ast0}\left(1430\right){n}$ with R and $J^P=1/2^-$ at a center-of-mass energy $W=2.91$ and $3.13$ GeV W is shown in \cref{fig 3}. It can be seen that, under the  assignment$J^P=1/2^-$, the differential cross sections at both energies exhibit a pronounced forward enhancement, which decreasing rapidly with increasing $|t'|$. The $\pi$ meson exchange dominates the forward region, whereas the individual contributions from the other particles are relatively small. Overall, the present model describes the measured cross sections at both energies reasonably well and reproduces their characteristic forward-peaked behavior.
	
	To further investigate the reaction mechanism of $K^-p\to\bar{K}_2^{*0}(1430)n$, we analyze the spin-density matrix elements (SDMEs) of the outgoing $\bar{K}_2^{*0}(1430)$ in the Gottfried--Jackson frame. The SDMEs provide information on the relative populations of the spin-projection states and the coherence between them, thereby imposing constraints on the production amplitudes that complement those from the unpolarized cross section. Reflection symmetry in the Gottfried--Jackson frame implies that the diagonal elements satisfy $\rho_{-\lambda,-\lambda}=\rho_{\lambda\lambda}$. The normalization condition therefore reduces to $\rho_{00}+2\rho_{11}+2\rho_{22}=1$.
	
	\cref{fig 4} shows the spin-density matrix elements $\rho_{00}$, $\rho_{11}$, $\rho_{22}$, $\rho_{1,-1}$, $\rho_{2,-2}$, and $\operatorname{Re}\rho_{20}$ of the $\bar{K}_2^{*0}(1430)$ in the Gottfried--Jackson frame as functions of $|t'|$ distribution. The experimental values are taken from Ref.~\cite{AguilarBenitez1971} and were extracted from the combined data samples at laboratory beam momenta of $p_{\mathrm{lab}}=3.9$ and $4.6\,\mathrm{GeV}/c$, corresponding to center-of-mass energies of $W\simeq 2.91$ and $3.13\,\mathrm{GeV}$, respectively. The theoretical results are obtained with the spin-parity assignment $J^P=1/2^-$ for the $s$-channel resonances. For an isolated $\bar{K}_2^{*0}(1430)$ resonance, the diagonal element $\rho_{22}$ gives the relative population of the $m=+2$ spin-projection state and is therefore nonnegative. The decay angular distribution analysis of Ref.~\cite{AguilarBenitez1971}, however, yielded negative values of $\rho_{22}$ at $|t'|<0.5\,\mathrm{GeV}^2$, as indicated by the open circles in \cref{fig 4}. The authors suggested that these values could arise from interference between the $K\pi$ $S$-wave amplitude and the resonant $D$-wave amplitude. This interference can affect the extraction of $\rho_{22}$ and precludes a direct interpretation of the negative fitted values as resonance populations. At $|t'|>0.5\,\mathrm{GeV}^2$, the extracted values of $\rho_{22}$ are consistent with the physical range. This region is therefore better suited for comparison with the present resonance-production model, although the experimental uncertainties remain substantial. Including $s$-channel resonances produces noticeable changes relative to background-only calculation, particularly in $\rho_{00}$, $\rho_{22}$, and $\rho_{1,-1}$. These changes reflect the sensitivity of the polarization observables to the resonance amplitudes and their interference with the background. The full model describes some of the experimental features, but discrepancies remain in several matrix elements. 
	
	\cref{fig 5} and \cref{fig 6} present predictions for the SDMEs as functions of the center-of-mass production angle $\cos\theta$ at $W=2.55$ and $2.85~\mathrm{GeV}$, respectively. The full model and the background-only calculation exhibit different angular dependences, including a sign change in $\rho_{1,-1}$ in the full model. These differences will help further test the production mechanism of the $K^-p\to\bar{K}_2^{*0}(1430)n$ reaction.
	
	\subsection{Production of the R with $J^P=3/2^+$}
	
\begin{figure}[htbp]
		\centering
		\includegraphics[width=1\linewidth]{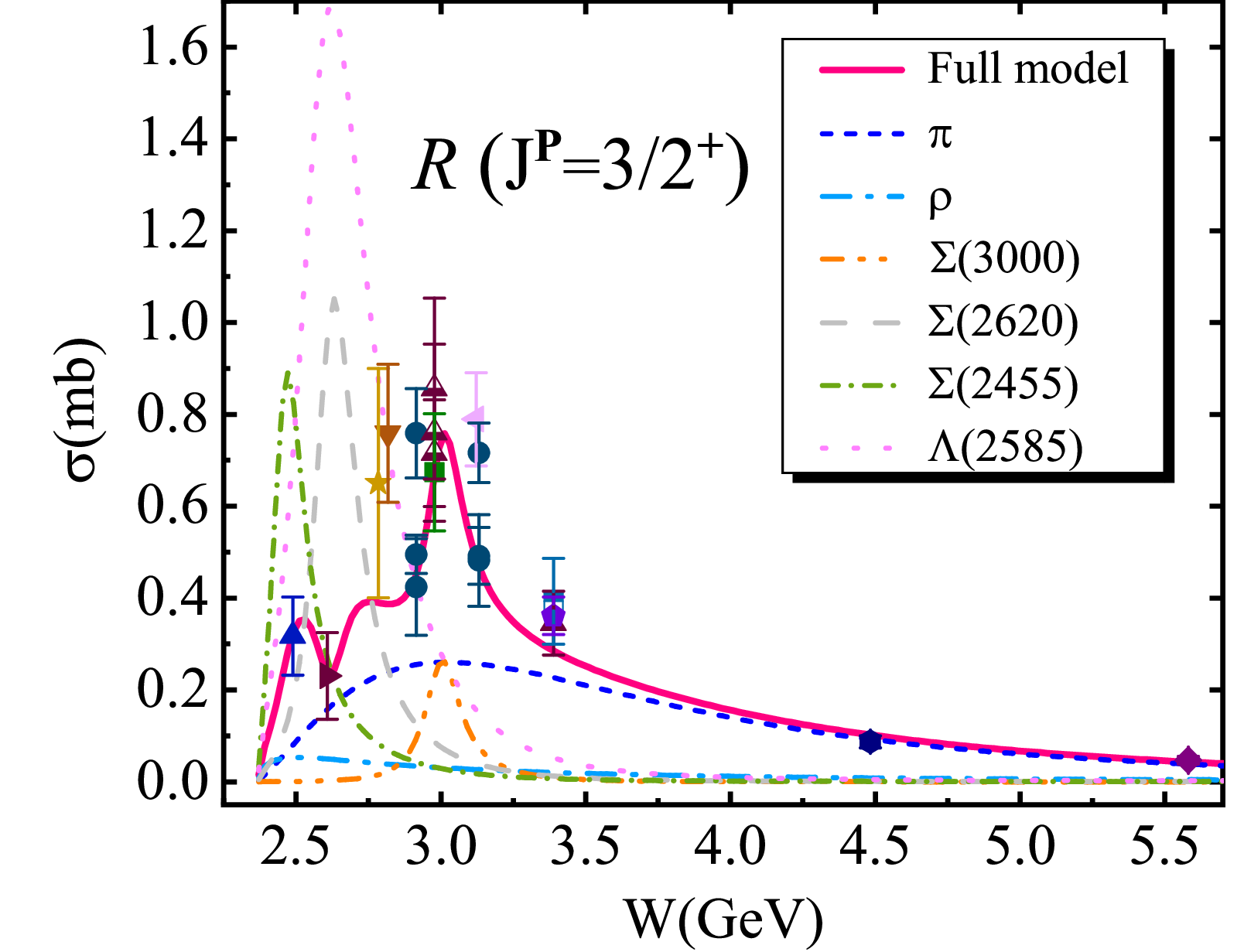}
		\caption{Total cross section for the $K^-p\to\bar{K}_2^{*0}(1430)n$ reaction as a function of the center-of-mass energy $W$. The experimental data are taken from Refs.~\cite{Ficenec1968,Focardi1965,Musgrave1967,McCubbin1975,AguilarBenitez1971,Schweingruber1968,Flaminio1979,Kang1968,Engelmann1972,Lauscher1975}, with different symbols representing data from different references. The calculations are performed using the fitted parameters listed in \cref{tab:32+}. The magenta solid line represents the full model calculation, including interference effects among different reaction mechanisms. The dashed lines in different colors represent the individual contributions from the $\pi$ and $\rho$ meson exchanges and the $\Sigma(3000)$, $\Sigma(2620)$, $\Sigma(2455)$, and $\Lambda(2585)$ resonances, respectively. Here, the spin-parity quantum number of the $R$ is $J^P=3/2^+$.}
		\label{fig 7}
	\end{figure}

	Following the same procedure adopted for the resonance $J^P=1/2^-$ of $R$, we also calculate the cross sections for the reaction $K^-p\to\bar{K}_2^{*0}(1430)n$ with $J^P=3/2^+$ assigned to $R$. The corresponding results are presented in \cref{fig 7} and \cref{fig 9}. We use the same fitting procedure of \cref{tab:12-} to the scenario $J^P=3/2^+$, treating the cutoff as a free parameter. The values of the fitted parameters are listed in \cref{tab:32+}, where $g_{R}^{3/2^+}\equiv g_{KN{R}}^{3/2^+}g_{K_2^*N{R}}^{3/2^+}$ denotes the product of the two coupling constants associated with $R$ in the amplitude for the assignment of $J^P=3/2^+$. The fit without the $R[3/2^+]$ contribution yields $\chi^2/\mathrm{d.o.f.}=11.35$, while the fit with the full model including the resonances yields a lower value of $\chi^2/\mathrm{d.o.f.}=3.82$. For $R[1/2^-]$, the $\chi^2/\mathrm{d.o.f.}=4.22$. These results indicate that, within the present model and fitting procedure, the $R{[3/2^+]}$ scenario provides a better fit to the experimental data than the $R{[1/2^-]}$ scenario.
	\begin{table}[h]
		\renewcommand\arraystretch{1.35}
		\caption{Fitted values of the free parameters with all experimental data in Ref.\cite{Ficenec1968,Focardi1965,Musgrave1967,McCubbin1975,AguilarBenitez1971,Schweingruber1968,Flaminio1979,Kang1968,Engelmann1972,Lauscher1975}}
		\label{fit}{\footnotesize\centering}
		\setlength{\tabcolsep}{3mm}
		\begin{tabular}{ccccccc}
			\hline\hline
			Parameter & Full model(with $R{[3/2^+]})$& without $R{[3/2^+]}$\\
			\hline
			$\Lambda_\pi$ &$0.55\pm0.02$ & $0.55\pm0.02$  \\
			$\Lambda_\rho$  & $1.06\pm0.07$& $1.06\pm0.07$ \\
			$\Lambda_s$  & $1.99\pm0.47$ & $-$ \\             
			$g_{\Sigma(3000)}^{3/2^+}$ & $0.16\pm0.02$ & $-$ \\           
			$g_{\Sigma(2620)}^{3/2^+}$ & $-0.55\pm0.35$ & $-$ \\
			$g_{\Sigma(2455)}^{3/2^+}$ & $-0.57\pm0.10$ & $-$ \\
			$g_{\Lambda(2585)}^{3/2^+}$ & $1.24\pm0.56$ & $-$ \\
			$\Gamma_{\Sigma(3000)}$(MeV) & $150\pm20$ & $-$ \\
			\hline
			$\chi^2/{\rm d.o.f.}$ & $3.82$ & $11.35$ \\
			\hline\hline
		\end{tabular}
		\label{tab:32+}
	\end{table}
	\begin{figure*}[t]
		\centering
		\subfloat{
			\includegraphics[width=0.49\textwidth]{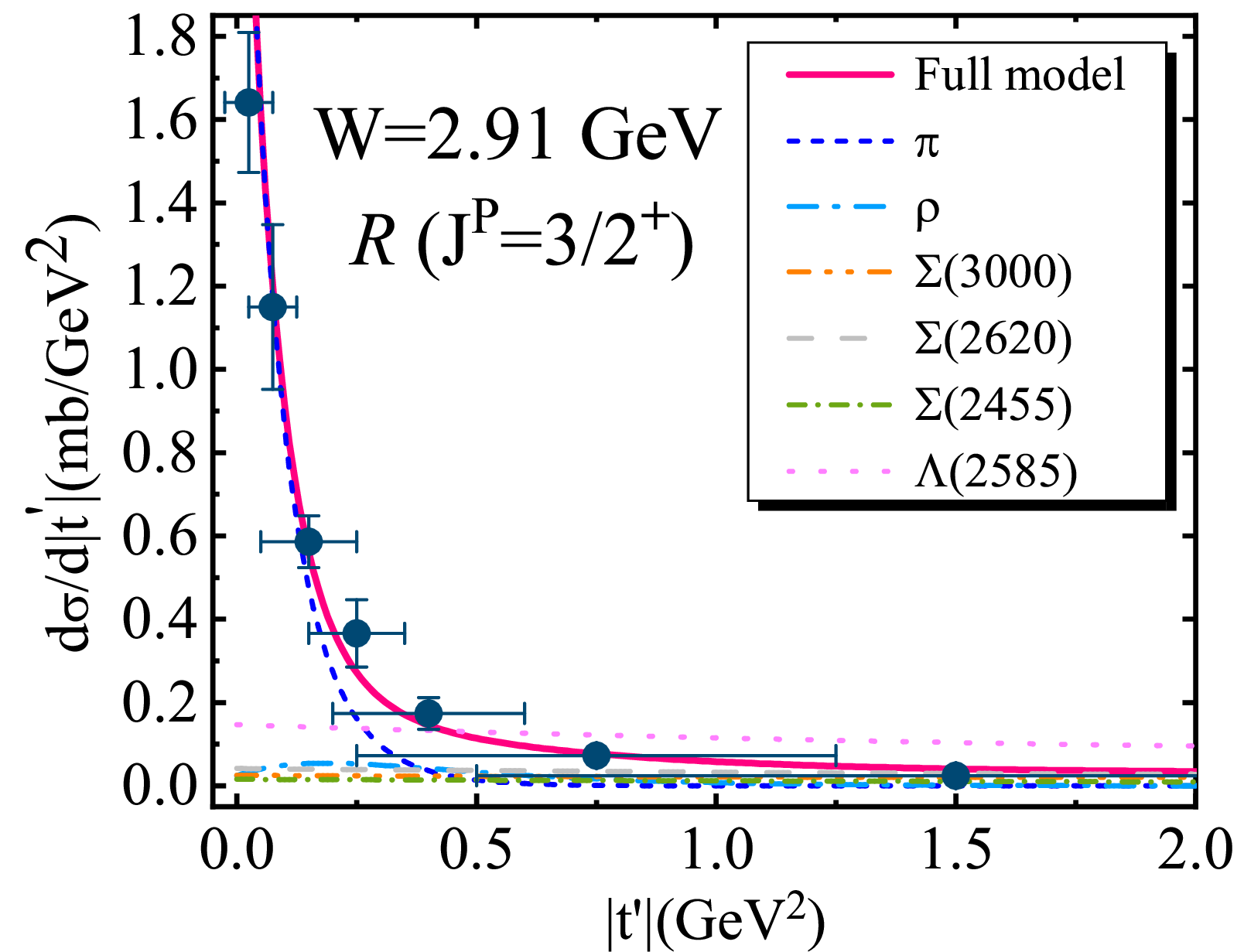}}
		\hfill
		\subfloat{
			\includegraphics[width=0.49\textwidth]{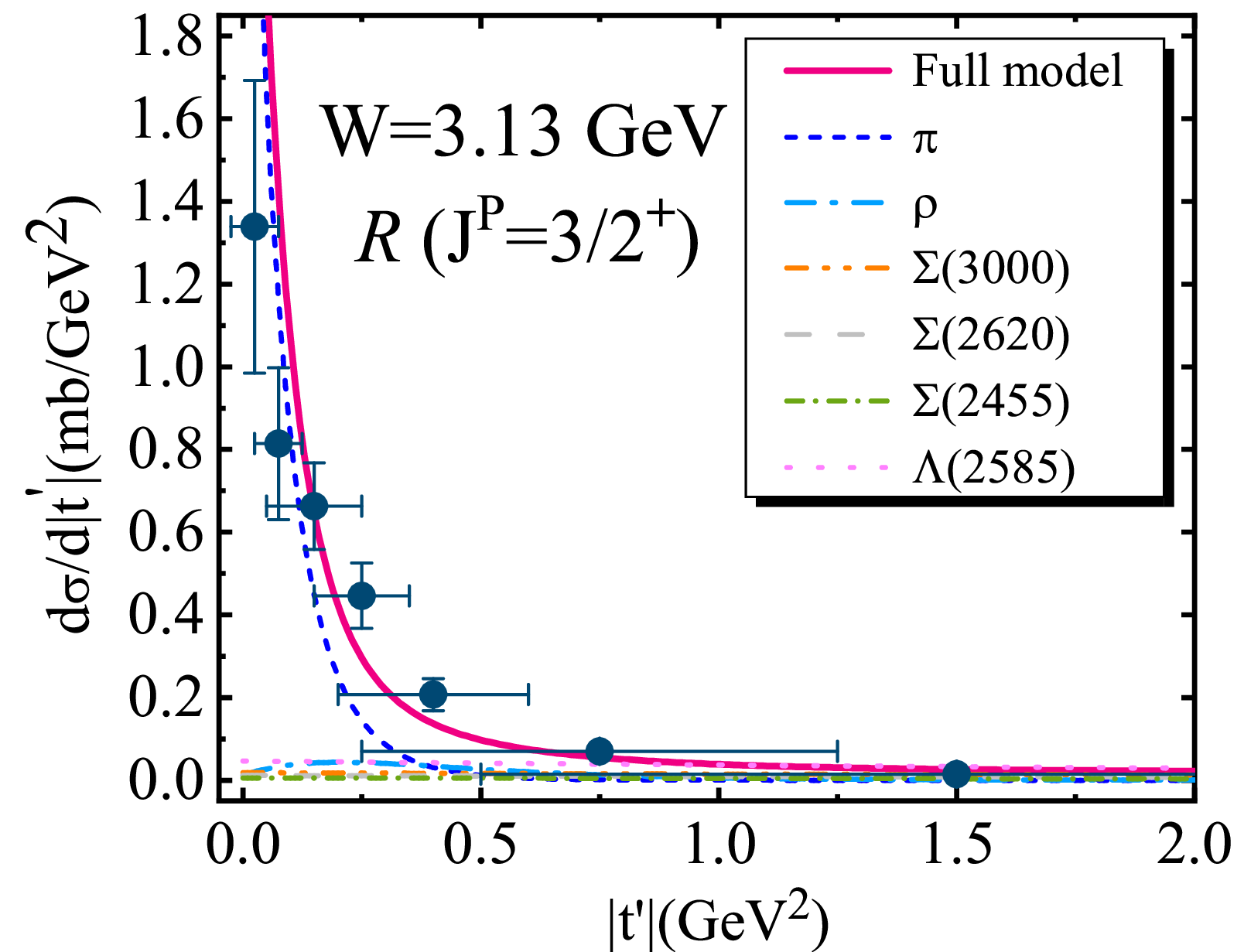}}
		\caption{ Differential cross section as a function of the momentum transfer variable $|t'|$ distribution for the $K^{-}p\rightarrow \bar{K}_{2}^{\ast 0}\left(1430\right)n$ reaction at W=2.91 GeV and W=3.13 GeV. 
			The experimental data are taken from Ref.\cite{AguilarBenitez1971}. Here, the notation is the same as that in \cref{fig 7}.}
		\label{fig 8}
	\end{figure*}
	\begin{figure*}[htbp]
		\centering
		\includegraphics[width=1\linewidth]{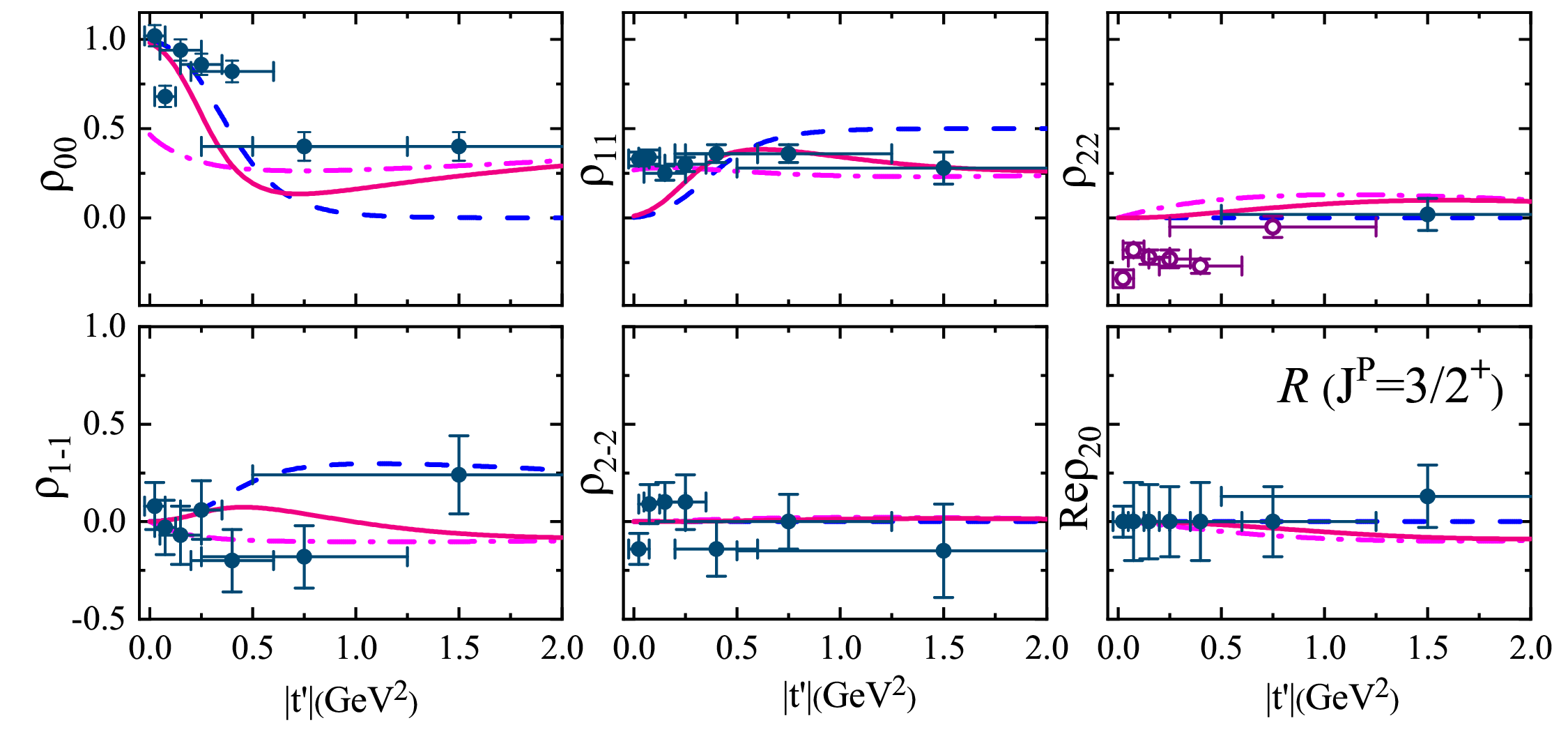}
		\caption{Spin-density matrix elements $\rho_{00}$, $\rho_{11}$, $\rho_{22}$, $\rho_{1-1}$, $\rho_{2-2}$, and $\mathrm{Re}\,\rho_{20}$ of the $\bar{K}_{2}^{*0}(1430)$ in the Gottfried--Jackson frame as functions of the reduced momentum transfer $|t'|$ distribution. The experimental data are taken from Ref.~\cite{AguilarBenitez1971} and were extracted from the combined samples at laboratory beam momenta $p_{\mathrm{lab}}=3.9$ and $4.6\,\mathrm{GeV}/c$, corresponding to center-of-mass energies $W=2.91$ and $3.13\,\mathrm{GeV}$, respectively. The magenta solid, blue dashed, and pink dash-dotted curves represent the full model, the $t$-channel background alone, and the $s$-channel resonance contribution alone, respectively. The purple open circles mark unphysical negative values extracted from the experimental data. The analysis in Ref.~\cite{AguilarBenitez1971} suggested that these values may arise from interference between the resonant signal and other $K\pi$ partial waves.Here, the spin-parity quantum number of the $R$ is $J^P=3/2^+$.}
		\label{fig 9}
	\end{figure*}
	\begin{figure*}[htbp]
		\centering
		\includegraphics[width=1\linewidth]{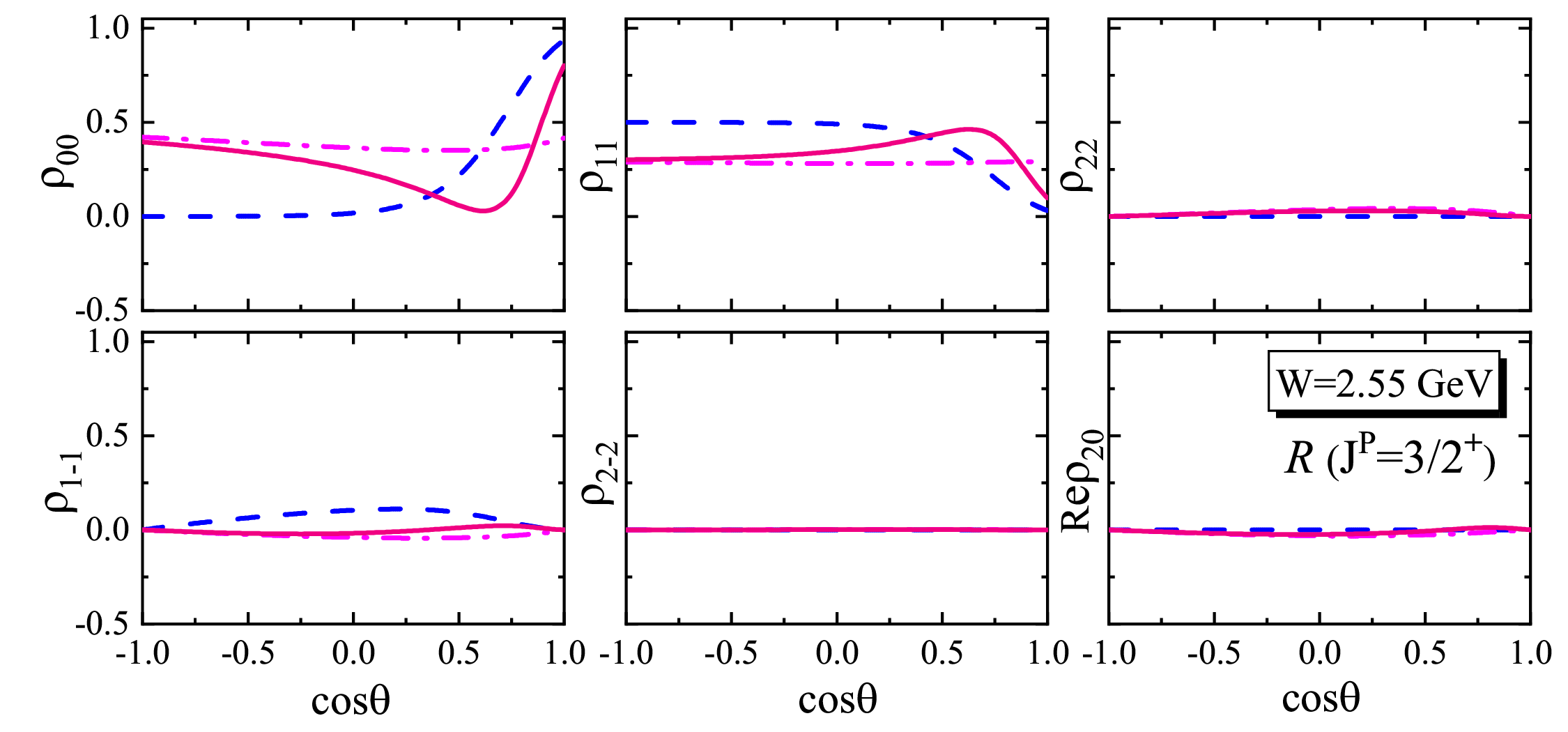}
		\caption{Predicted angular distributions of $\rho_{00}$, $\rho_{11}$, $\rho_{22}$, $\rho_{1,-1}$, $\rho_{2,-2}$ and $Re\rho_{20}$ as functions of $\cos\theta$ for the reaction $K^-p\to\bar{K}_2^{*0}(1430)n$  at the center-of-mass energy $W=2.55~\mathrm{GeV}$. Here, the notation is the same as that in \cref{fig 9}. }
		\label{fig 10}
	\end{figure*}
	\begin{figure*}[htbp]
		\centering
		\includegraphics[width=1\linewidth]{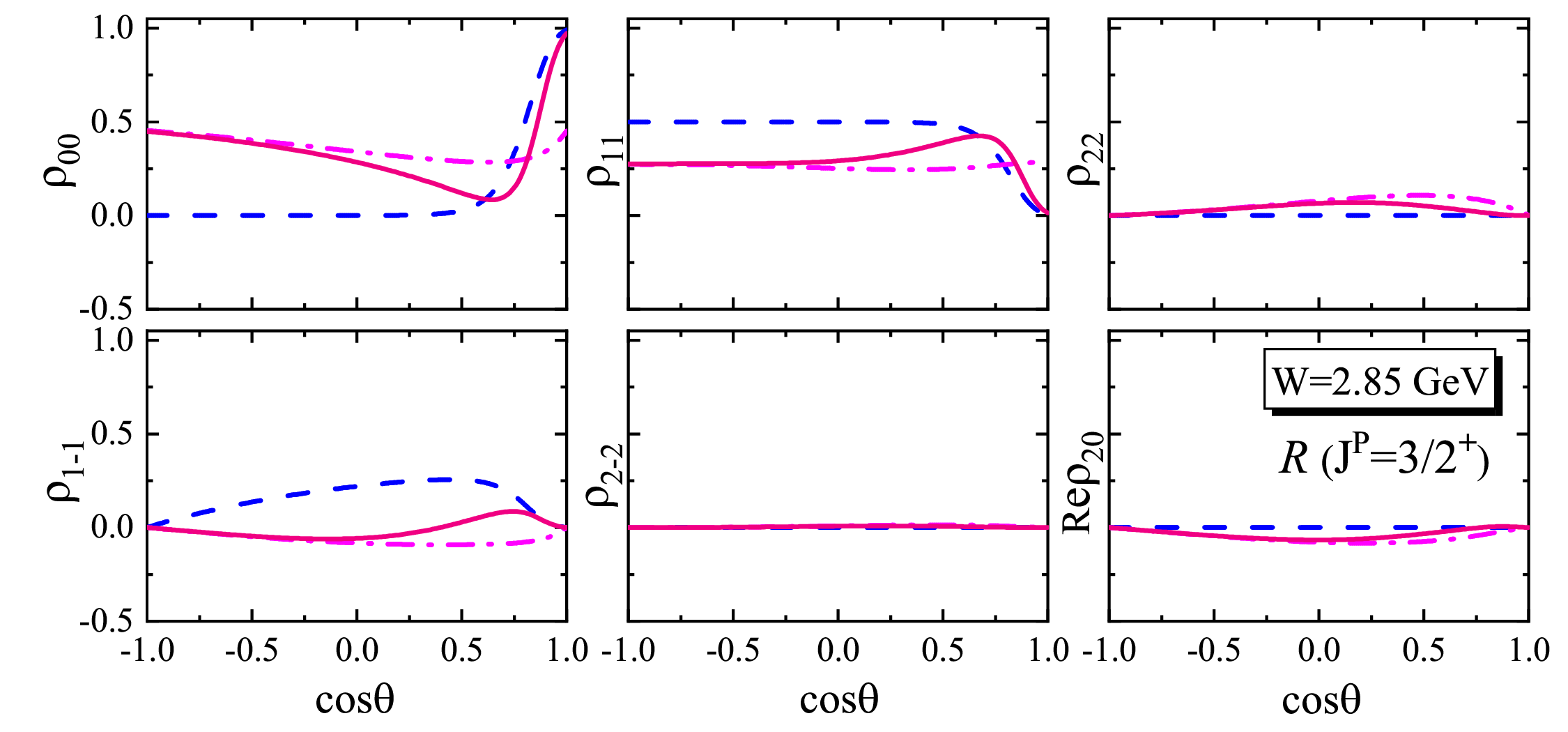}
		\caption{Predicted angular distributions of $\rho_{00}$, $\rho_{11}$, $\rho_{22}$, $\rho_{1,-1}$, $\rho_{2,-2}$ and $Re\rho_{20}$ as functions of $\cos\theta$ for the reaction $K^-p\to\bar{K}_2^{*0}(1430)n$  at the center-of-mass energy $W=2.85~\mathrm{GeV}$. Here, the notation is the same as that in \cref{fig 9}.}
		\label{fig 11}
	\end{figure*} 
	
	\cref{fig 7} shows the total cross section for the reaction $K^-p\to\bar{K}_2^{*0}(1430)n$ with spin-parity $J^P=3/2^+$ for the intermediate resonances. The peak near $W\simeq 3\,\mathrm{GeV}$ is approximately $100\,\mu\mathrm{b}$ higher than that in \cref{fig 2}. Although the contributions of the individual resonances differ, the overall energy dependence is very similar in the two cases. \cref{fig 8} shows the $t'$ distributions for the reaction $K^-p\to\bar{K}_2^{*0}(1430)n$ in $W=2.91$ and $3.13\,\mathrm{GeV}$ for the assignment $J^P=3/2^+$. These distributions closely resemble those shown in \cref{fig 3}. The two spin-parity assignments yield similar unpolarized cross sections over the kinematic range considered. Consequently, these cross sections alone provide insufficient sensitivity to distinguish between production mechanisms involving $s$- channel resonances with $J^P=1/2^-$ and $J^P=3/2^+$.
	
	\cref{fig 9} presents the SDMEs calculated with the $J^P=3/2^+$ of the resonance $R$. As in the case $J^P=1/2^-$, including the resonance amplitudes and their interference with the background substantially modifies the background-only predictions, particularly for $\rho_{00}$, $\rho_{11}$, and $\rho_{1,-1}$. Compared with \cref{fig 9} and \cref{fig 4}, both calculations give a similar behavior near the forward limit. In larger $|t'|$, the assignment $J^P=3/2^+$ produces larger $\rho_{00}$ and $\rho_{11}$ and smaller $\rho_{22}$. In this region, $\rho_{22}$ is about $0.1$ for $J^P=3/2^+$, compared to about $0.25$ for $J^P=1/2^-$. The off-diagonal element $\rho_{2,-2}$ remains close to zero for $J^P=3/2^+$, while the $J^P=1/2^-$ calculation develops a positive contribution in intermediate and large $|t'|$. The predictions for $\operatorname{Re}\rho_{20}$ exhibit similar trends. Thus, the SDMEs show a stronger dependence on the spin-parity assignment.
	
	The predicted angular distributions at $W=2.55$ and $2.85\,\mathrm{GeV}$, shown in \cref{fig 10,fig 11}, exhibit a suppression of $\rho_{22}$ compared with those in \cref{fig 5,fig 6}, with the most pronounced separation occurring at intermediate scattering angles for $W=2.85\,\mathrm{GeV}$. At this energy, the $J^P=3/2^+$ scenario also yields a less pronounced negative minimum in $\rho_{1,-1}$ and a reduced magnitude of $\rho_{2,-2}$. These features suggest that spin-dependent observables can provide complementary constraints beyond unpolarized cross-section measurements when distinguishing between the two spin-parity hypotheses. Nevertheless, the relatively broad binning and sizable uncertainties of the existing SDMEs data currently limit their discriminating power. More precise polarization measurements would therefore be valuable for further testing the underlying production dynamics.
	
	\section{Dalitz process and experimental feasibility}\label{zhangjie4}
	
\begin{figure}[htbp]
		\centering
		\includegraphics[width=1\linewidth]{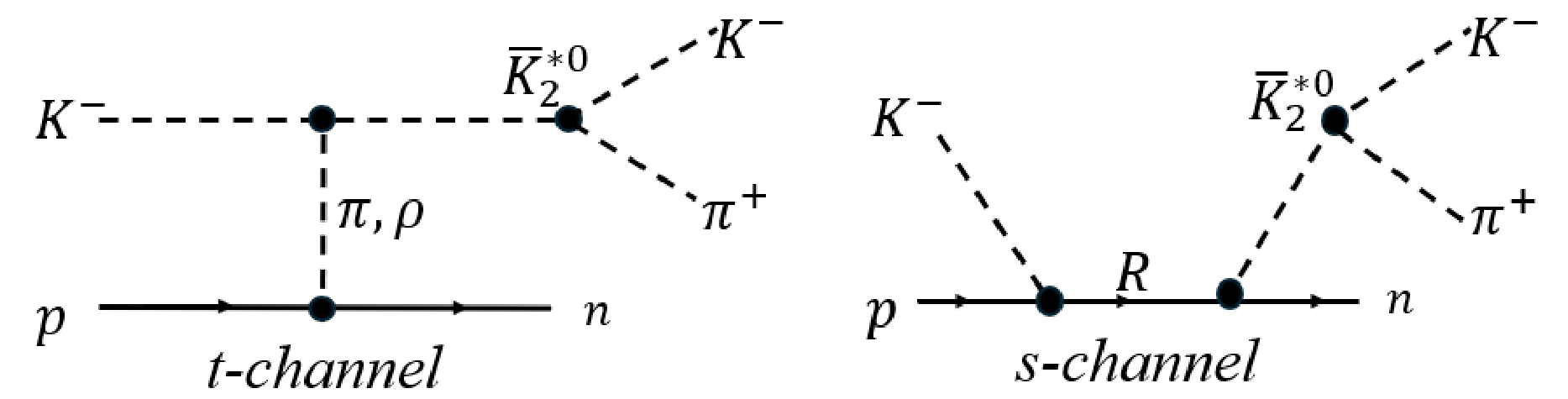}
		\caption{Feynman diagrams for the $K^- p \rightarrow K^-\pi^+ n$ reaction. }
		\label{fig 12}
	\end{figure}

	In the $K^{-}p\rightarrow \bar{K}_{2}^{*0}(1430)n$ reaction $K_{2}^{*}(1430)$ cannot be observed directly in experiments and must be identified by reconstructing the final-state particles produced in its decay. Considering that the branching ratio for the decay of the $K_{2}^{*}(1430)$  to $K\pi$ channel can reach $49.9\%$~\cite{PDG2026}, it is necessary to investigate the Dalitz process $K^{-}p\rightarrow \bar{K}_{2}^{*0}(1430)n\rightarrow K^-{\pi^+}n $,which can provide valuable information for future experimental measurements. The corresponding tree-level Feynman diagrams for the reaction $K^{-}p\rightarrow \bar{K}_{2}^{*0}(1430)n\rightarrow K^-{\pi^+}n$ are shown in \cref{fig 12}. Because the two assignments yield similar total cross sections for the reaction $K^-p\to \bar{K}_2^{*0}(1430)n$, we use the scenario $J^P=3/2^+$ for the Dalitz calculation. In General, the invariant mass spectrum of the Dalitz process is defined based on the corresponding two-body production process\cite{Kim:2017nxg},
	\begin{align}
		\frac{d\sigma_{K^{-}p\to \bar{K}_{2}^{*0}n\to K^-\pi^+ n}}{dM_{K^-\pi^+}}
		&\approx \frac{2 M_{\bar{K}_{2}^{*0}} M_{K^-\pi^+ }}{\pi}
		\times \nonumber\\
		&\frac{\sigma_{K^{-}p\to \bar{K}_{2}^{*0}n}\, \Gamma_{\bar{K}_{2}^{*}\to K^-\pi^+}}{\left(M_{K^-\pi^+}^2 - M_{\bar{K}_{2}^{*0}}^2\right)^2+ M_{\bar{K}_{2}^{*0}}^2 \Gamma_{\bar{K}_{2}^{*0}}^2}
	\end{align}  
	where $M_{K^-\pi^+}$ is the invariant mass of the system $K^-\pi^+$, while ${\varGamma }_{\bar{K}_{2}^{\ast 0}\left(1430\right)}$ and ${\varGamma}_{\bar{K}_{2}^{\ast 0}\left(1430\right)}$ represent the total width and the decay width of $\bar{K}_{2}^{\ast 0}\left(1430\right)$, respectively. In our calculation, we take ${\varGamma}_{\bar{K}_{2}^{\ast 0}\left(1430\right)\rightarrow K^-\pi^+ }$= 36.3 MeV. 
	\begin{table}[h]
		\renewcommand\arraystretch{1.35}
		\caption{The total cross section of ${K^{-}p\rightarrow K^-{\pi^+}n}$ and ${K^{-}p\rightarrow \bar{K}_{2}^{*0}(1430)n \rightarrow K^-\pi^+n}$. Here, the $\sigma_2$ represents experimental cross section datas of ${K^{-}p\rightarrow K^-\pi^+n}$~\cite{Musgrave1967,Schweingruber1968,Kang1968,Tiecke1972,Engelmann1972},while $\sigma_1$ is the calculated cross section of ${K^{-}p\rightarrow \bar{K}_{2}^{*0}(1430)n \rightarrow K^-\pi^+n}$.}
		\label{fit}{\footnotesize\centering}
		\setlength{\tabcolsep}{5mm}
		\begin{tabular}{ccccccc}
			\hline\hline
			$W$ (GeV)& $\sigma_1$ (mb) &  $\sigma_2$ (mb) &($\sigma_1/\sigma_2$)\\
			\hline
			2.78 & 0.388 & 0.860 & 45.21\%\\
			\hline
			2.98 & 0.713 & 1.356 & 52.59\%\\
			\hline
			3.02 & 0.758 & 1.070 & 70.92\%\\
			\hline
			3.12 & 0.469 & 1.222 & 38.44\%\\
			\hline
			3.38 & 0.291 & 0.883 & 32.98\%\\
			\hline\hline
		\end{tabular}
		\label{dalitzsjb}
	\end{table}
	\begin{figure}[htbp]
		\centering
		\includegraphics[width=1\linewidth]{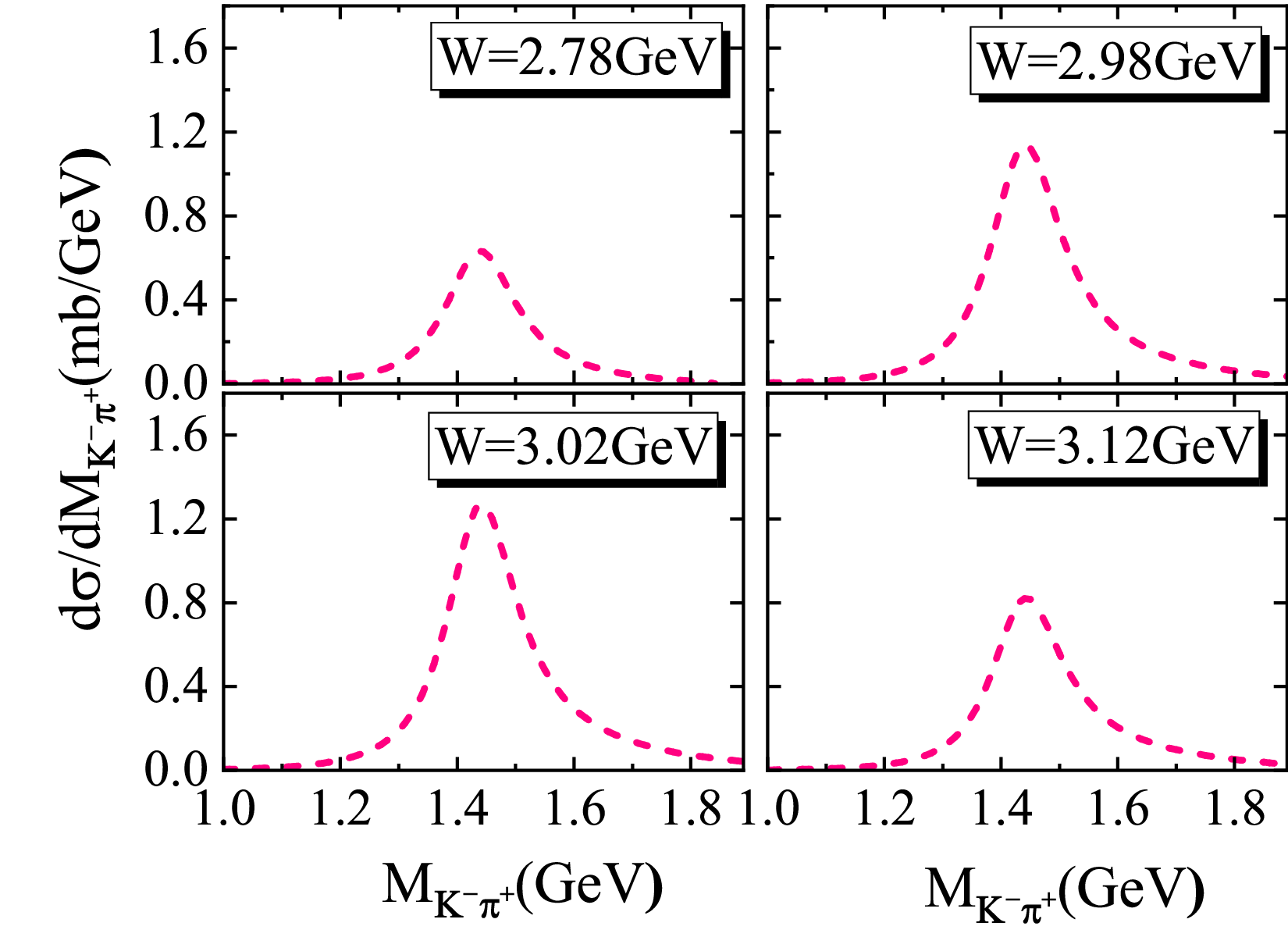}
		\caption{The invariant mass distribution $d\sigma_{{K^-}{p}\rightarrow {\bar{K}_{2}^{\ast 0}\left(1430\right){n}\rightarrow {K^-\pi^+n}}}/$ $dM_{K^-\pi^+}$ at different c.m. energies  W =2.78 GeV, 2.98 GeV, 3.02 GeV and 3.12 GeV .}
		\label{fig 13}
	\end{figure}

	The calculated invariant-mass distributions $K\pi$ are shown in \cref{fig 13}. At all four energies shown in \cref{fig 13}, the $K^-\pi^+$ invariant-mass spectrum exhibits a pronounced peak near $M_{K^-\pi^+}=1.43\,\mathrm{GeV}$, corresponding to the  resonance $\bar{K}_2^{*0}(1430)$. The peak height varies with the center-of-mass energy, reflecting the energy dependence of the production cross section. These results suggest that the $K^-\pi^+$ invariant-mass spectrum can provide a clear signal for the experimental reconstruction of $\bar{K}_2^{*0}(1430)$.

	Assessing the feasibility of detecting $\bar{K}_2^{*0}(1430)$ in $K^-p$ scattering, we compare the theoretical total cross section $\sigma_1$ for $K^-p \to \bar{K}_2^{*0}(1430)n \to K^-\pi^+n$ with the measured total cross section $\sigma_2$ for $K^-p \to K^-\pi^+n$ and calculate their ratio, $\sigma_1/\sigma_2$, the results are listed in \cref{dalitzsjb}.The minimum ratio reaches $32.98\%$ at the center-of-mass energy between 2.78 and $3.38~\mathrm{GeV}$, which indicates that the total cross section for $K^-p \to \bar{K}_2^{*0}(1430)n$ reconstructed through the $K^-\pi^+n$ final state is large enough to yield sufficient events for experimental measurements. In addition, the ratio reaches a maximum of $70.92\%$ at $W=3.02~\mathrm{GeV}$. Together with the clear resonance peak in \cref{fig 13}, the above results indicate that the $K^-\pi^+n$ final state offers promising prospects for reconstructing and studying the reaction $K^-p \to \bar{K}_2^{*0}(1430)n$, providing a basis for future experimental investigations.
	
	\section{SUMMARY}\label{zhangjie5}
	In this study, we investigated the production mechanism of the $K^-p \to \bar{K}_2^{*0}(1430)n$ reaction within an effective Lagrangian approach and examined the role of high-mass hyperon excitations.The model includes Reggeized $\pi$ and $\rho$ meson exchanges in the $t$-channel and four candidate hyperon resonances in the $s$- channel, namely $\Sigma(3000)$, $\Sigma(2620)$, $\Sigma(2455)$, and $\Lambda(2585)$. We consider two scenarios in which all four candidate resonances are assigned $J^P = 1/2^-$ and $J^P = 3/2^+$, respectively. We calculated the total cross section, the differential cross section as a function of the reduced momentum transfer $t'$ distribution, and the spin-density matrix elements (SDMEs) of the outgoing tensor meson, and compare the results with the available experimental data. The $t$- channel contribution dominates the differential cross section at forward angles but cannot reproduce the structure in the total cross section near the center-of-mass energy $W\simeq 3.0\,\mathrm{GeV}$. Including the $s$- channel resonances improves the description of the total cross section in this energy region while preserving the forward enhancement. The two spin-parity assignments yield cross sections with similar energy and momentum-transfer dependences, making them difficult to distinguish using the available cross-section data.
	
	The spin-density matrix elements (SDMEs) of the outgoing $\bar{K}_{2}^{*0}(1430)$ provide complementary constraints on the relative strengths and interference of the helicity amplitudes. Although the two spin-parity assignments yield similar unpolarized cross sections, the calculated SDMEs exhibit distinct dependences on the momentum transfer and the production angle.  These differences indicate that the polarization observables are sensitive to the spin structure of the intermediate hyperon amplitudes. The sizable uncertainties and broad kinematic bins of the available polarization data limit their discriminating power. The assignment $J^{P}=3/2^{+}$  provides a somewhat better general description of the available data than $J^{P}=1/2^{-}$. Nevertheless, the differences between the two scenarios are insufficient to establish the spin-parity assignments of the intermediate resonances.
	
	We further investigated the three-body process $K^-p \to \bar{K}_2^{*0}(1430)n \to K^-\pi^+n$. The calculated  invariant-mass spectra of $K^-\pi^+$ exhibit a clear peak $\bar{K}_2^{*0}(1430)$ near $1.43\,\mathrm{GeV}$ at all four centers of mass energies considered. Together with the comparison between the calculated resonant contribution and the measured cross sections $K^-p \to K^-\pi^+n$, these results suggest that the $K^-\pi^+n$ final state offers a promising channel for reconstructing $\bar{K}_2^{*0}(1430)n$ production. Several experimental facilities, including J-PARC\cite{Aoki2021JPARC}, AMBER\cite{Adams2018AMBER} and the proposed HHaS at HIAF\cite{HHaS2026}, provide promising opportunities for future studies of strange hadron production and spectroscopy. We encourage future experiments in these facilities to perform more precise measurements of the  reaction $K^-p\to\bar{K}_2^{*0}(1430)n$, particularly the total and differential cross sections over a wider energy range. Measurements of the spin-density matrix elements (SDMEs) at different energies and scattering angles would also be valuable for further constraining the helicity amplitudes and distinguishing between different spin-parity assignments. More comprehensive studies of resonance contributions, interference effects, and polarization observables would help us improve our understanding of the underlying reaction dynamics. We hope that the present work will provide useful theoretical guidance for future experimental investigations and contribute to a deeper understanding of strange tensor meson production and hadron spectroscopy.\\
	\section*{ACKNOWLEDGMENTS}   
	
	This work is supported by the National Natural Science Foundation of China under Grants No.~12565018, No.~12247101 , and No.~12065014, and by the Natural Science Foundation of Gansu Province under Grant No.~22JR5RA266.

\end{document}